\documentclass[11pt,a4paper]{article}
\usepackage[T1]{fontenc}
\usepackage{lmodern,microtype}
\usepackage[hmargin=0.75in,top=25mm,bottom=22mm,footskip=23pt]{geometry}
\usepackage{amsmath,amssymb,amsthm}
\usepackage{tikz,float}
\usetikzlibrary{arrows.meta}
\usepackage[font=small,labelsep=period]{caption}
\usepackage{algorithm}
\usepackage[noend]{algpseudocode}
\algrenewcommand\algorithmicrequire{\textbf{Input}\enspace}
\algrenewcommand\algorithmicensure{\textbf{Output}\enspace}
\usepackage[round,authoryear]{natbib}
\usepackage[hidelinks]{hyperref}
\newcommand{\algcall}[2]{\hyperref[alg:#1]{\Call{#1}{#2}}}

\newcommand{\papertitle}{Optimal Generalized Sorting}
\newcommand{\firstauthor}{Majid Daliri}
\newcommand{\secondauthor}{Lester Mackey}
\newcommand{\authoremail}[1]{\href{mailto:#1}{\nolinkurl{#1}}}
\hypersetup{pdftitle={\papertitle},pdfauthor={Majid Daliri and Lester Mackey},
  pdfsubject={Exact generalized sorting with O(n log n) expected edge comparisons},
  pdflang={en},bookmarksnumbered=true}
\newtheorem{theorem}{Theorem}
\newtheorem{lemma}{Lemma}
\newcommand{\E}{\mathbb E}
\newcommand{\Prb}{\mathbb P}

\newcommand{\floor}[1]{\left\lfloor #1\right\rfloor}
\definecolor{knownblue}{RGB}{36,97,157}
\definecolor{testochre}{RGB}{136,79,2}
\definecolor{mistake}{RGB}{157,45,73}
\newcommand{\mistakeedge}[1]{\textcolor{mistake}{\textbf{\texttt{#1}}}}
\tikzset{vertex/.style={circle,draw=black!75,fill=white,minimum size=16pt,
  inner sep=0pt,font=\small\ttfamily},
  allowed/.style={draw=black!55,line width=.65pt},
  guess/.style={-{Straight Barb[length=4.5pt,width=4pt]},draw=black!65,line width=.65pt},
  wrong/.style={-{Stealth[length=5pt,width=5pt]},draw=mistake,line width=1.1pt,
  dash pattern=on 3.3pt off 1.8pt},
  recorded/.style={-{Stealth[length=5pt,width=4.5pt]},draw=knownblue,line width=1.2pt}}
\newcommand{\examplevertices}{%
  \foreach \id/\xx/\yy in {a/0/1.18,b/0/0,c/1.45/0,d/1.45/1.18,
    e/2.9/0,f/2.9/1.18,g/4.35/.59}
    \node[vertex,example vertex \id/.try] (\id) at (\xx,\yy) {\id};}
\newcommand{\exampleedges}[2]{\foreach \from/\dest in {#2}
  \draw[#1] (\from) -- (\dest);}
\begin{document}
\begin{center}
{\Large \renewcommand{\thefootnote}{\fnsymbol{footnote}}%
 \papertitle\par}
\vspace{\baselineskip}
\small
\begin{minipage}[t]{.42\linewidth}\centering
  {\large \firstauthor}\\[3pt]
  New York University\\[1pt]
  \authoremail{daliri.majid@nyu.edu}
\end{minipage}%
\begin{minipage}[t]{.42\linewidth}\centering
  {\large \secondauthor}\\[3pt]
  Microsoft Research New England\\[1pt]
  \authoremail{lmackey@microsoft.com}
\end{minipage}
\end{center}

\begin{abstract}
In generalized sorting (Huang, Kannan, and Khanna, FOCS, 2011), one aims
to order a set of \(n\) vertices using a restricted set of comparisons
specified by a known graph. The near-optimal algorithm of Khanna,
Putterman, and Song (2026) solves this problem with \(O(n\log^4 n)\)
expected comparisons whenever the hidden order is identifiable. 
We refine their
method for predicting edge directions to recover the hidden order with \(O(n\log n)\) expected comparisons, matching the sharp $\Theta(n\log n)$ complexity of classical sorting.\footnote[1]{The Lean~4 formalization is available at
   \href{https://github.com/majid-daliri/generalized-sorting-lean/tree/5cbb09a40ef46d2fd8a13e92a885b459bfef6f90}%
   {\nolinkurl{github.com/majid-daliri/generalized-sorting-lean}}.}
\end{abstract}

\section{Introduction}
\label{sec:intro}
\begin{figure}[H]
\centering\small
\begin{minipage}[c]{.47\linewidth}\centering
\begin{tikzpicture}[x=1.02cm,y=.93cm]
  \examplevertices
  \exampleedges{allowed}{c/d,d/e,e/f,f/g,a/d,c/e,d/f,e/g}
  \exampleedges{recorded}{a/b,b/c}
\end{tikzpicture}
\end{minipage}\hfill
\begin{minipage}[c]{.49\linewidth}\centering
Hidden order \(\pi\), from first to last\par\smallskip
\(\mathtt a\quad\mathtt b\quad\mathtt c\quad\mathtt d\quad\mathtt e\quad\mathtt f\quad\mathtt g\)
\end{minipage}
\caption{The example has seven vertices and ten allowed comparisons. For the reader, we name the vertices alphabetically by their position in the hidden order. The algorithm treats the letters as names and learns their order from comparisons.
The blue arrows are the two queried edges.}
\label{fig:input}
\end{figure}
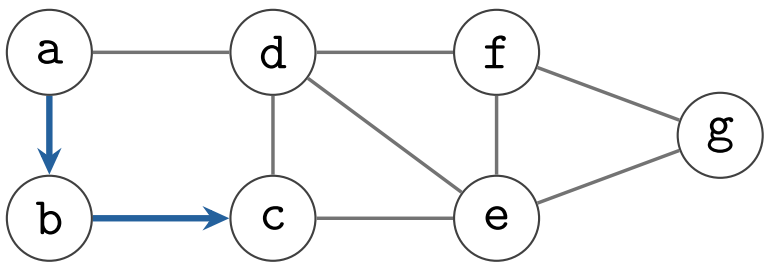

In ordinary sorting, we are free to compare any pair of elements to determine their hidden ordering. In generalized sorting, a known simple graph \(G=(V,E)\) on \(n\ge2\) vertices specifies which pairs we can compare \citep{hkk}. A query to \(\{u,v\}\in E\) reveals which endpoint comes first in a hidden total order \(\pi\).
Some forbidden comparisons can still be inferred. In Figure~\ref{fig:input}, for instance, \(\mathtt a\) and \(\mathtt c\) share no edge, yet the answers \(\mathtt a\to\mathtt b\) and \(\mathtt b\to\mathtt c\) determine their order.

To determine the true order from the allowed comparisons, we need an edge between each consecutive pair in \(\pi\). Swapping two such vertices \(u\) and \(v\) changes only their relative order, since every other vertex lies before both or after both. If \(\{u,v\}\notin E\), the two orders give identical answers on every edge. When all consecutive edges are present, their answers form a chain that determines \(\pi\) by transitivity. We call an order satisfying this condition a \emph{promised order}.

The first subquadratic algorithm for arbitrary graphs used \(O(n^{3/2}\log n)\) comparisons and succeeded with high probability~\citep[Theorem~3.8]{hkk}. On a graph with \(m\) edges, \(O(\sqrt{mn}\log n)\) comparisons suffice with the same guarantee~\citep[Theorem~20]{kn}. With \(O(n)\) forbidden pairs, \(O(n\log n)\) deterministic comparisons recover the induced partial order~\citep[Theorem~6]{br}. A four-cycle algorithm for arbitrary graphs uses \(O((n\log n)^{4/3})\) comparisons and succeeds with probability at least \(1-1/n\)~\citep[Theorem~1]{bf}.

Recently, a prediction-based algorithm brought the bound on arbitrary graphs to \(O(n\log^4 n)\) expected comparisons~\citep[Theorem~1.1]{kps}.
\citet[Theorem~1]{mumey} matched this bound in time polynomial in \(n\).
A \emph{prediction} guesses a direction for each edge. The guess \(u\to v\) says that \(u\) comes before \(v\) and is wrong if \(v\) comes first. With \(w\) mistakes, a repair algorithm recovers the hidden order using \(O(n\log n+w)\) comparisons with high probability~\citep[Theorem~1.1]{lu} and in expectation~\citep[Lemma~2.3]{kps}. The \(O(n\log^4 n)\) algorithm predicts all edges with \(O(n\log n)\) expected mistakes~\citep[after Lemma~2.2]{kps}.
We introduce a randomized construction that matches this accuracy using only
\(O(n\log n)\) expected comparisons.

\begin{theorem}\label{thm:main}
For every \(n\)-vertex comparison graph \(G\), there is a randomized
algorithm that always recovers any hidden order \(\pi\) whose consecutive
pairs are edges of \(G\). For each such order, it uses \(O(n\log n)\)
edge comparisons in expectation. This bound is optimal in the worst case.
\end{theorem}

For a fixed graph \(G\), let \(N(G)>0\) count its promised orders, one for
each Hamiltonian path in each direction. Choose an order uniformly and fix
the algorithm's random choices. The answer sequences of an always-correct
algorithm form a binary prefix code for these orders, so their mean length
is at least \(\log_2 N(G)\)~\citep[Theorem~5.3.1]{ct}. Averaging over the
random choices gives the same expected lower bound for some promised order.
On the complete graph \(N(G)=n!\), giving the matching \(\Omega(n\log n)\)
lower bound~\citep[Problem~8-1]{clrs}. The same bound holds for graphs
of minimum degree at least \(n/2\), which have \(n^{\Omega(n)}\) Hamiltonian
cycles~\citep[Theorem~1.1]{ck}.

\paragraph{Choosing which edges to revisit.}
Our algorithm first predicts which endpoint of each edge comes first, then
uses those predictions to recover the hidden order. Within each stage, we
use sampled comparisons to choose a smaller set of edges to revisit. We
\emph{freeze} the guesses on the other edges and bound the mistakes they
contribute. An edge is \emph{unresolved} while its guess can still change.

A dense stage starts with an exponent \(b\) and at most \(n2^b\) unresolved
edges. Every run leaves at most \(n2^{b/2}\) of them unresolved. For each fixed hidden order it uses \(O(nb)\)
comparisons and freezes \(O(nb)\) wrong guesses in expectation. An edge
missed by a coarse cut gets another chance at a finer scale before its
guess becomes final.

\smallskip\noindent\emph{What one cut can do.}
The stage first searches for sets rich in mistakes and refits their guesses
to meet a starting mistake allowance. A cut with shrink factor \(r\) selects
at most a \(1/r\) fraction of a batch to revisit. Each attempt draws \(n\)
batch edges independently and uniformly with replacement, compares them,
and keeps the wrong draws as \emph{mistake records}. It groups edges into lists by
their guessed later endpoint and uses lists hit by these records as
landmarks to find more mistakes. Conditional on the record count,
revealing the records at fixed positions leaves the others independent.
The sampling bound holds for all such position sets at once, including
those chosen by the algorithm. On a sufficiently dense batch within the
allowance, a cut costs \(O(n)\) expected comparisons. Its bound on missed
mistakes grows quadratically in \(r\), up to logarithmic factors in \(r\)
and the number of mistakes per vertex. Shrinking the whole stage in one
cut would require \(r=2^{b/2}\), making this bound exponential in \(b\).

\smallskip\noindent\emph{Routing across scales.}
All edges start in the coarsest layer with their guesses fixed.
A cut sends selected edges up one layer and the others down. At the top,
selected edges stay there. At the bottom, we freeze the guesses on edges
sent down. We defer sparse batches to the next stage. Coarser layers are
visited less often, with at most one cut per tick.

Give a waiting edge more weight in a coarser layer and when its next visit
is further away. As the wait shortens or an edge moves down, its weight
falls. So few edges move up that the total waiting weight falls by at
least half per tick. After \(O(b)\) ticks, at most \(n2^{b/2}\) edges are
waiting or deferred. To count mistakes, give a wrong guess more weight as
it moves \emph{down} and a fixed positive weight once frozen. Under the
starting allowance, the initial mistake weight is \(O(n)\). Since the cut
bound depends on the actual number of mistakes in its batch, the expected
increase in mistake weight is only \(O(n)\) per tick. Thus \(O(b)\) ticks
freeze \(O(nb)\) wrong guesses and cost \(O(nb)\) comparisons in expectation.
The initial fits cost \(O(nb)\) in expectation as well. The chance that
they exceed the allowance times the number of input edges is \(O(nb)\),
so charging all edges on that event preserves both bounds.

Algorithm~\ref{alg:Sort} begins with \(b_0\) the smallest power of two
greater than \(L=\lfloor\log_2 n\rfloor+1\), so \(b_0=\Theta(\log n)\)
and \(n2^{b_0}\) covers all edges. There can be \(\Theta(\log\log n)\)
dense stages, but each pays only for its current exponent. For both
comparisons and frozen mistakes, their budgets sum to
\[
       O\!\left(n\left(b_0+\frac{b_0}{2}+\frac{b_0}{4}+\cdots\right)\right)
       = O(nb_0)=O(n\log n).
\]
Once \(b^2\) is at most a fixed multiple of \(L\), a terminal sweep
completes the prediction within the same budget. Starting from these
guesses, repair always recovers the true order using \(O(n\log n)\)
additional comparisons in expectation.

Section~\ref{sec:prelim} shows how to recover the order from the guesses.
Sections~\ref{sec:cut} and~\ref{sec:weights} show how to find a small
set of edges where mistakes concentrate and revise the guesses on those
edges. Sections~\ref{sec:passes} and~\ref{sec:route} combine these steps
into stages. Section~\ref{sec:overview} gives the full prediction procedure
and combines the costs of prediction and repair to prove Theorem~\ref{thm:main}.

\begin{algorithm}[H]
\caption{Generalized sorting by prediction and repair}\label{alg:Sort}
\small
\begin{algorithmic}[1]
\Require A graph \(G=(V,E)\) on \(n\ge1\) vertices and an oracle giving the earlier endpoint of each queried edge.
\Ensure The hidden order \(\pi\), assuming every consecutive pair in \(\pi\) is an edge.
\State Start an empty comparison cache shared by all calls.
\State Set \(L=\lfloor\log_2 n\rfloor+1\) and \(b_0=2^{\lfloor\log_2 L\rfloor+1}\).
\State \(P\gets\algcall{Predict}{E,b_0}\). \Comment{Predict one direction per edge.}
\State \Return \(\algcall{Repair}{G,P}\). \Comment{Recover the order from the guesses and edge comparisons.}
\end{algorithmic}
\end{algorithm}

\section{Preliminaries}\label{sec:prelim}
\paragraph{Orders and comparisons.}
Give the vertices distinct identifiers. The comparison transcript lists the
edges queried and their answers. We call information \emph{public} when the
algorithm can compute it from the graph, its random choices, and the transcript
so far. The identifiers are public. They order the edges
lexicographically by their two identifiers, with the smaller identifier
first. A guessed arrow points from the guessed earlier endpoint (its
\emph{tail}) to the guessed later endpoint (its \emph{head}).
Write \(u<_\pi v\) when \(u\) precedes \(v\) in the hidden order. The
true direction of an edge points from its earlier endpoint to its later
one. We use \(F\subseteq E\) for the current set of allowed comparisons
and \(f=|F|\) for its size. Throughout the algorithm \(n=|V|\), including
vertices isolated in \(F\). Only the final recovery of the order uses
the promise that \(E\) contains every consecutive pair.

\paragraph{Predictions and restrictions.}
A prediction \(P\) assigns a direction to each edge of \(F\). Let \(B\)
be the set of edges where \(P\) disagrees with \(\pi\) and let \(w=|B|\).
If we retain \(A\subseteq F\) for further comparisons and freeze the
current guesses on \(F\setminus A\), those frozen guesses contribute
exactly \(|B\setminus A|\) mistakes to the final prediction. Predictions
assembled on disjoint edge sets can contain cycles. The recovery
procedure accepts any such prediction.

\paragraph{Sampling and query cost.}
For a sample with replacement, first fix the history at the start of the
call. Each position is then drawn independently from the stated distribution.
An edge drawn twice occupies two positions. The first comparison puts its
answer in a cache shared by every stage, so later occurrences use the same
answer for free. Every procedure has access to this cache, the original
vertex set, and the public identifiers. Some distributions include a blank outcome. It fills one
position and requires no comparison or redraw. In a random subset, one coin decides whether to include
each eligible edge. A uniform permutation orders every specified item once,
without replacement. Each procedure sets its sampling budget from public quantities before
making the corresponding draws.

Fix a nonempty \(F\) and a prediction \(P\). Draw \(n\) edges
independently and uniformly from \(F\) with replacement. Compare each
drawn edge and keep it whenever its answer contradicts \(P\).
Write \(Q\) for the number kept and \(Y_1,\ldots,Y_Q\) for these
\emph{records} in their original order. The algorithm can recognize a
mistake after comparing the drawn edge, even though the set \(B\) of all
mistakes is unknown. In the figure,
\(\mathtt{uv}\) denotes the undirected edge \(\{\mathtt u,\mathtt v\}\).

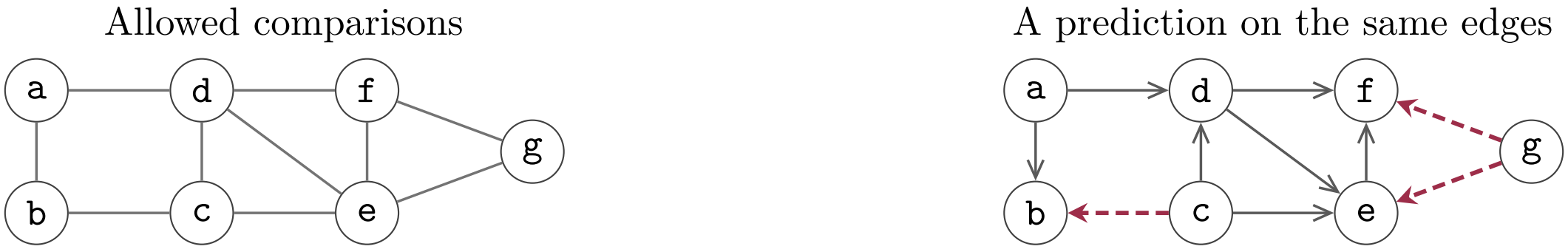
\begin{figure}[H]
\centering
\begin{minipage}[c]{.48\linewidth}\centering\small
Allowed comparisons\par\smallskip
\begin{tikzpicture}[x=1.02cm,y=.93cm]
  \examplevertices
  \exampleedges{allowed}{a/b,b/c,c/d,d/e,e/f,f/g,a/d,c/e,d/f,e/g}
\end{tikzpicture}
\end{minipage}\hfill
\begin{minipage}[c]{.48\linewidth}\centering\small
A prediction on the same edges\par\smallskip
\begin{tikzpicture}[x=1.02cm,y=.93cm]
  \examplevertices
  \exampleedges{guess}{a/b,c/d,d/e,e/f,a/d,c/e,d/f}
  \exampleedges{wrong}{c/b,g/e,g/f}
\end{tikzpicture}
\end{minipage}
\caption{The hidden order is \(\mathtt{a,b,c,d,e,f,g}\). Directing the
same edges according to \(\mathtt{a,c,b,d,g,e,f}\) gives the prediction
on the right. The dashed burgundy arrows mark its three mistakes on
\mistakeedge{bc}, \mistakeedge{eg}, and \mistakeedge{fg}. In one run,
seven independent uniform draws with replacement give
\(\mathtt{ab},\mathtt{bc},\mathtt{ef},\mathtt{bc},\mathtt{eg},\mathtt{cd},\mathtt{ef}\)
in that order.}\label{fig:example}
\end{figure}

In Figure~\ref{fig:example}, \(f=10\) and \(w=3\). From an empty cache,
the seven draws require comparisons on five distinct edges. Draws
2, 4, and 5 contradict the prediction, so the
record list is \((Y_1,Y_2,Y_3)=(\mathtt{bc},\mathtt{bc},\mathtt{eg})\).
Both occurrences of \(\mathtt{bc}\) count. Suppose we revisit the
triangle \(A=\{\mathtt{ef},\mathtt{eg},\mathtt{fg}\}\).
Two record positions lie outside \(A\), both at \(\mathtt{bc}\).
Among the graph edges, exactly one wrong guess lies outside \(A\).
The algorithm can count the record positions from its transcript.
The number of distinct mistakes left outside is the quantity to bound.

If \(w>0\), then for
each \(q\) of positive probability,
\begin{equation}\label{eq:records}
 Q\sim{\rm Bin}(n,w/f),\qquad
 (Y_1,\ldots,Y_q)\mid Q=q\ \sim\ {\rm Unif}(B)^{\otimes q}.
\end{equation}
Here \({\rm Bin}(n,p)\) counts successes in \(n\) independent trials of
success probability \(p\), and \({\rm Unif}(B)^{\otimes q}\) is the law
of \(q\) independent uniform draws from \(B\) with replacement.
To see the identity, condition first on the positions of the wrong draws. At those
positions the original independent draws are uniform on \(B\), and their
joint law is the same for every choice of positions of size \(q\).
Averaging over the positions gives \eqref{eq:records}. If \(w=0\),
the record list is empty.

\paragraph{Notation.}
For a nonnegative integer \(q\), write \([q]=\{1,\ldots,q\}\), with \([0]=\varnothing\). We write \(\mathbf 1\{D\}\) for the
indicator of an event \(D\), and \(\Prb,\E\) for probability and expectation
over the random choices, with the graph and hidden order fixed.
A sample size or round budget written with \(\Theta\) uses a fixed
multiplier and is rounded to an integer. The constants are fixed before
the algorithm starts. A budget may depend on earlier answers, such as the
number of mistakes in a first sample. The proofs give the precise
choices and rounding.

\paragraph{A tail bound for independent samples.}
Write \(\rho(t)=1-t+t\ln t\) for \(t>0\). If \(X\) is a sum of
independent variables in \([0,1]\) with mean \(\mu>0\), the Chernoff
bound is \(e^{-\mu\rho(t)}\) for \(\Prb\{X\le t\mu\}\) when \(0<t<1\)
and for \(\Prb\{X\ge t\mu\}\) when \(t>1\). In the exponential-moment
bound of \citet[Sections~1.4--1.5]{dp}, use
\(\E e^{zX}\le\exp(\mu(e^z-1))\) and set \(z=\ln t\).
For \(0<\alpha\le1\) we also use the usual exponents
\(\rho(1-\alpha)\ge\alpha^2/2\) and \(\rho(1+\alpha)\ge\alpha^2/3\),
with the endpoint interpreted by continuity \citep[Eq.~(1.7)]{dp}.
\subsection{From edge predictions to the exact order}\label{sec:repair}
\phantomsection\label{alg:Repair}The repair theorem of \citet{lu}, in the expected-cost form stated by
\citet[Lemma~2.3]{kps}, reduces sorting to prediction. Give
\(\textsc{Repair}(G,P)\) the original graph and any directions \(P\)
on its edges, including directions that form cycles. For a fixed
promised order and a prediction with \(w\) mistakes, it returns that
order on every run using \(O(n\ln(2+n)+w)\) expected edge comparisons.
The algorithm receives \(G\), \(P\), and access to the comparison oracle.
The count \(w\) enters only the analysis. Our decision tree uses the
certificate method of \citet[Section~3]{lu} with one shared priority
order and a finite set of feasible orders.

\smallskip\noindent\emph{Choosing a comparison.}
Draw one uniform permutation of \(E\times E\) without replacement,
independently of the prediction history. This gives a priority to each
ordered pair of edges, including \((e,e)\). All vertices use this same
priority order throughout repair. Start with all promised orders and
keep those consistent with the repair answers. If one remains, return it.
An edge is \emph{known} when all remaining orders give it the same
direction. A predicted incoming arrow is \emph{possible} when at least
one remaining order agrees with it. Both tests use finite enumeration.

To choose the next query, start with no admitted vertices. Every edge
whose predicted head has been admitted has a known direction, so paths
inside the admitted set can be followed using known answers. Two possible
arrows into a vertex \emph{block} its admission if either tail is outside
the admitted set or if the tails are incomparable by directed paths
inside it. A tail reaches itself, so the pair \((e,e)\) blocks admission
precisely when its possible arrow has a tail still outside.
Choose the least unadmitted vertex for which every blocking pair contains
an edge with unknown direction. The consecutive-edge promise guarantees
that such a vertex exists whenever one is needed.

If there is a blocking pair at this vertex, choose the first one in
priority order and read its distinct edges. Otherwise its possible incoming
tails form a chain. If a possible incoming direction is unknown, read
the edge from the last tail in that chain. After either query, keep the
orders consistent with the answers and restart admission. If all possible
incoming directions are known and there is no blocking pair, admit the
vertex and continue. Each query round resolves a previously unknown
direction, so the true order survives and the set of feasible orders
strictly shrinks.

For example, take the edges of Figure~\ref{fig:input}. Suppose repair
chooses \(\mathtt d\), the admitted graph contains the known path
\(\mathtt a\to\mathtt b\to\mathtt c\), and the possible incoming arrows
are \(\mathtt a\to\mathtt d\) and \(\mathtt c\to\mathtt d\), with at least
one direction unknown. The last tail is \(\mathtt c\). The answer
\(\mathtt c<_\pi\mathtt d\) also certifies \(\mathtt a<_\pi\mathtt d\)
by transitivity. The opposite answer exposes the wrong guess
\(\mathtt c\to\mathtt d\).

\smallskip\noindent\emph{Counting the queries.}
Fix \(P\) and the true order. For the analysis, repeatedly admit the
least vertex outside the admitted set whose correctly predicted incoming
arrows have tails already admitted and forming a chain. This sequence
is independent of the random priorities. Each time repair actually
admits a vertex, its possible incoming directions are settled and every
smaller unadmitted vertex has a known blocking pair. Thus the admitted
vertices form a prefix of this fixed sequence throughout each restart.
For each vertex, assign to each ordered pair of correct incoming arrows
the first stage when their tails are admitted and comparable. Give all
other pairs a smaller value.
When repair reads a blocking pair with two correct guesses, every earlier
correct pair at this vertex has already become comparable. The selected
pair therefore sets a strict record for the stage value in priority order.
At position \(i\) of a uniform permutation this happens with probability
at most \(1/i\), even with ties. Thus each vertex contributes at most
\(\sum_{i=1}^{|E|^2}1/i=O(\ln(2+n))\) expected records.

Each query round can now be charged to a wrong guess it exposes, to the
correct incoming edge with the latest tail at a vertex, or to one of
these records.
Reading the queried edges settles the charge, so it is used at most once.
There are \(w\) wrong guesses, at most one last edge per vertex, and at most
two edge reads per round. This gives the stated expected bound. Because
the priorities are fresh, the same bound applies conditional on the
prediction history.

\section{Finding mistakes in a small set of edges}\label{sec:cut}
Given a prediction \(P\) on the current edge set \(F\), we want a small
set \(A\) to contain as many mistakes as possible. Write \(f=|F|>0\)
for the edge count, \(d=f/n\) for the number of edges per original vertex,
and \(B\) for the wrong edges. The algorithm knows the desired shrink
factor \(r\ge2\) and a total mistake allowance \(nS\), where \(S\ge0\).
It learns about the actual count \(w=|B|\) only through comparisons.

The procedure \(\textsc{Cut}(F,P,r,S)\) returns at most \(f/r\)
edges to revisit. A wrong guess outside that set is a \emph{miss}. We
bound the expected number of misses when \(w\le nS\) and
\begin{equation}\label{eq:density-floor}
             d\ \ge\ \big[(1+S)r\ln(4+n)\big]^4 .
\end{equation}
For one attempt we group edges by their guessed tails on the left and
their guessed heads on the right. A \emph{monitor} is a sampled
row whose incident edges help flag columns. A \emph{landmark} is a
column chosen from the mistake records to rank rows. A \emph{reference}
is a sampled neighbor used to test how highly a row ranks in its column.

\subsection{Sampling the wrong guesses}
Make a left copy of each guessed tail and a right copy of each guessed
head. At each copy list its incident edges in public identifier order.
Partition this list into successive blocks of \(\floor d\) edges and
a final shorter block if necessary. Each nonempty block is a separate
list. There are at most \(n+f/\floor d\le3n\) lists
on either side since \(d\ge2\). Write \(u\) for a left list (a row) and
\(v\) for a right list (a column). Every edge occupies exactly one cell \((u,v)\).
A cell is empty when no edge joins its row and column. Simplicity of
the graph gives at most one edge per cell, and each list has at most
\(d\) neighbors. A neighbor of a row or column means a list on the
opposite side joined by an occupied cell. Order lists publicly by vertex identifier and then by block number
at that vertex. Each list inherits its vertex's hidden rank.
A cell is wrong exactly when its column precedes its row.

Draw \(n\) edges of \(F\) independently and uniformly with replacement,
and compare them using the cache. Let \(q\) be the observed number of
wrong draw positions and let \(Y_1,\ldots,Y_q\) be the edges there, in
draw order and with repetitions. By \eqref{eq:records}, conditional on the
count \(Q=q>0\), their law is that of independent uniform draws from \(B\)
with replacement. Since \(\E Q=w/d\), the observable \(dq\)
estimates \(w\).

Each landmark must cover at least \(t+1\) new rows. Choose this cutoff
and the landmark budget \(k\) together so that
\begin{equation}\label{eq:pars2}
 t+1=\Theta(1+d/r),\qquad k=\Theta(nr/d),\qquad (t+1)k\ge3n .
\end{equation}
There are at most \(3n\) rows, so \(k\) landmarks suffice. Call \(q\)
\emph{active} when it exceeds a fixed multiple of \(k\) and is at most a
fixed multiple of \(n(1+S)/d\). The lower endpoint leaves enough records
to test an order. The upper endpoint is above twice the largest possible
mean under the allowance \(w\le nS\). An inactive count returns \(\varnothing\).

For an active count, the sampling scale \(H=\Theta(\ln(2+r+dq/n))\)
grows logarithmically with the shrink factor and the estimated number
of mistakes per vertex. Use
\begin{equation}\label{eq:pars1}
 \underbrace{\ell=\Theta(krH)}_{\text{monitor draws}},\qquad
 \underbrace{j=\Theta(rH)}_{\text{references per column}},\qquad
 \underbrace{m=\Theta(j/r)}_{\text{reference cutoff}} .
\end{equation}
All columns share the monitors. Each has its own references. A row
fails the reference test if at least \(m\) of them tie or outrank it.

\begin{proof}[Choice of the sampling budgets]
Fix \(c=64\) throughout the restriction procedure. Take
\(t=\lfloor d/(c^3r)\rfloor\) and \(k=\lceil3c^3nr/d\rceil\).
Then \(t+1>d/(c^3r)\), so \((t+1)k\ge3n\), even when \(t=0\).
Use the active interval \(4k<q\le2n(1+S)/d\). For such a count take \(H=\ln(16c+r+2dq/n)\) and set
\[
  \ell=\lceil c^2krH\rceil,\qquad j=\lceil c^3rH\rceil,\qquad
  m=\lceil j/(16cr)\rceil .
\]
These are the joint choices used in the estimates. Since \(d\le n\),
\(r\ge2\), and \(H\ge1\), rounding preserves the displayed orders.
\end{proof}

\subsection{Turning an order of the records into a candidate}
\noindent\emph{Flag columns.} Write \(\mathcal I\) for the set of
occupied row--column pairs. Each pair represents an edge predicted to
point from its row to its column. Each mistake record in \(Y\) stores
its row, its column, and its position in the list of wrong draws. All
columns use the same list of monitors.

\phantomsection\label{alg:FlagColumns}Give each row one of \(3n\) slots
and leave the rest blank. Draw \(\ell\) slots independently and uniformly
with replacement. At every column appearing in \(Y\), compare its edges
to the drawn monitors. Choose the lexicographically first permutation
of the monitor positions that places wrong monitors before correct ones
at every record column. Now, at every column, compare
the edge to its first incident monitor, if there is one. Let \(\Phi\)
be the columns where that guess is wrong.

A blank touches no column. Each draw hits a given row with probability
\(1/(3n)\), independently of the record identities given \(q=|Y|\).
For a column with \(z\) wrong rows the chance of missing all of them is
at most \(\exp(-\ell z/(3n))\), exponentially small in \(H\) when
\(z\) is of order \(n/(kr)\) or larger.

At a record column \(v\), a correct monitor \(x\) and a wrong monitor
\(y\) satisfy \(x<_\pi v<_\pi y\). Decreasing hidden rank therefore
respects all the required precedences. The comparisons at the record columns determine a compatible
permutation. An unflagged
record column consequently has only correct incident monitors.

\smallskip\noindent\emph{Choose landmarks.}\phantomsection\label{alg:Landmarks}
Scan the records in their proposed order \(\sigma\), starting with an
empty list \(T\) and no covered rows. When the column of record \(Y_i\)
is unflagged and meets more than \(t\) uncovered rows, append its
original index \(i\) to \(T\) and cover all its neighboring rows.
The resulting list \(T\) gives the landmarks in order.

Each selection covers at least \(t+1\) new rows, so there are at most
\(3n/(t+1)\le k\) landmarks. Repeating a column cannot add it twice.
This rule adapts the neighborhood compression of \citet[Lemma~3]{mumey}. To
\emph{mark} a row, read its edge to the first landmark it meets and mark
it if the guess is wrong. A row meeting none is unmarked. Rank rows by
their incidence bits in landmark order. Zero beats one at the first
difference. Break ties by public row order (vertex identifier, then block
number).

\smallskip\noindent\emph{Rank the remaining cells.} Independently for
each column \(v\), draw \(j\) independent references with replacement.
Each draw chooses a neighboring row with probability
\(1/d\) per neighbor and a blank with probability \(1-\deg(v)/d\),
where \(\deg(v)\) is the number of its neighbors. Thus the highest
\(t\) neighbors receive at most \(jt/d\) references in expectation.
The reference cutoff \(m\) exceeds this mean by a fixed factor.
The reference draws use only public incidences and fresh randomness.
Conditional on \(q\), they are independent of the records, the monitors,
and the random indices used to check an order. Set the references aside
until an order is fitted. For a cell \((u,v)\)
let \(N_v(u)\) count real references at \(v\) that rank at least as high as \(u\).
The candidate consists of all cells satisfying at least one of
\begin{equation}\label{eq:rule}
  v\text{ is flagged},\qquad u\text{ is marked},\qquad N_v(u)<m.
\end{equation}
A blank contributes zero to \(N_v(u)\). A reference equal to \(u\)
contributes one on every draw. For a proposed order, \eqref{eq:rule}
defines a candidate mathematically. The algorithm queries all row
marks only for the order it finally chooses, at most one comparison
per row. While choosing the order it needs only a local check.

\subsection{Checking a proposed order}\label{sec:check-order}
\phantomsection\label{alg:Check}To check record \(Y_i=(u,v)\), keep its
row \(u\), its column \(v\), the proposed order \(\sigma\), and the
ordered landmarks \(T\) fixed. The stored answer gives \(v<_\pi u\).
If \(v\) is flagged, return \textsc{Pass}. Otherwise scan the landmarks
up to and including the place of \(Y_i\) in \(\sigma\). Let \(i'\) be the index
of the first whose column meets \(u\). If there is none, or if \(i'=i\),
return \textsc{Pass}. Otherwise read the edge from \(u\) to the column
\(a\) of \(Y_{i'}\). If \(a<_\pi u\), return \textsc{Pass}. If \(u<_\pi a\),
the two answers give \(v<_\pi u<_\pi a\). Return \((i,i')\) as a
certificate that the two columns appear in the wrong order.

A passing record has one of three explanations. A flag puts the
record in the candidate. A wrong edge to its first landmark marks
its row, which also puts it in the candidate. This includes \(i'=i\),
since the record itself is a known mistake. Finally, if no landmark
in the prefix meets \(u\), then \(v\) was skipped with at most \(t\)
uncovered neighbors. These neighbors have only zero bits through the
prefix and outrank every neighbor already covered. Thus \(u\) is among
the highest \(t\) neighbors of \(v\), the rows the reference test is
designed to keep.

To illustrate a single check, take \(\mathtt c\to\mathtt b\) and
\(\mathtt g\to\mathtt e\) from Figure~\ref{fig:example} as recorded mistakes.
Consider a proposal placing the head \(\mathtt e\) before
\(\mathtt b\), with \(\mathtt e\) the first landmark incident to the
row \(\mathtt c\) and \(\mathtt b\) unflagged. This is an illustration
of the local check with those flags and landmarks fixed. Its one
comparison certifies the order of two record heads that share no edge.

\begin{figure}[H]
\centering
\begin{tikzpicture}[x=1cm,y=1cm,>=Stealth]
  \node[vertex] (b) at (0,0) {b};
  \node[vertex] (c) at (3.2,0) {c};
  \node[vertex] (e) at (6.4,0) {e};
  \draw[recorded] (b) --
    node[above,knownblue,font=\small]{recorded answer} (c);
  \draw[->,draw=testochre,line width=1pt] (c) --
    node[above,testochre,font=\small]{new comparison} (e);
  \draw[->,densely dotted,line width=1pt] (b.south) .. controls
    (1.5,-.9) and (4.9,-.9) .. (e.south);
  \node[font=\small,below] at (3.2,-.70) {precedence certified by the two answers};
\end{tikzpicture}
\caption{The blue arrow gives the recorded answer \(\mathtt b<_\pi\mathtt c\).
The ochre arrow shows the new comparison. Its answer \(\mathtt c<_\pi\mathtt e\)
rules out every proposed rank
assignment placing \(\mathtt e\) at or before \(\mathtt b\).
The dotted arrow is the inferred order of \(\mathtt b,\mathtt e\).
Only the two solid arrows are queried graph edges.}\label{fig:audit}
\end{figure}
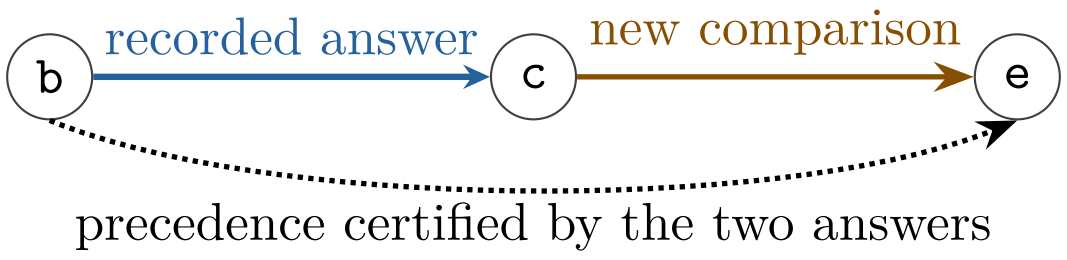

\subsection{Fitting an order to the records}\label{sec:grid}
Maintain the set \(\mathcal X\) of assignments \(x\in\{0,\ldots,q\}^q\)
satisfying all stored strict precedences. Coordinate \(x_i\) represents
the rank assigned to the column of original record \(Y_i\). The distinct
true column ranks can be numbered from \(0\) to at most \(q-1\), using
the same number for repeated heads, so \(\mathcal X\) is nonempty.
Compute \(\bar x_i=|\mathcal X|^{-1}\sum_{x\in\mathcal X}x_i\) by
enumeration. Propose the order of these means, smallest first, breaking
ties by original record index. How many times can a check reject this
proposal before the search must accept an order?

\begin{lemma}\label{lem:grid}
Let \(\mathcal X\) be the nonempty set of assignments in
\(\{0,\ldots,M\}^q\) satisfying fixed precedences \(x_a<x_b\),
where \(M\ge0\) and \(q\ge1\) are integers and \(a,b\in[q]\).
Draw \(X\) uniformly from \(\mathcal X\). For any \(i,j\in[q]\),
if \(\E X_i\ge\E X_j\), then \(\Prb\{X_i\ge X_j\}=\Omega(1)\),
with an absolute lower bound.
\end{lemma}
\begin{proof}
Set \(Z=X_i-X_j\) and \(A_t=\{x\in\mathcal X:x_i-x_j=t\}\), so
\(\Prb\{Z=t\}=|A_t|/|\mathcal X|\). The segment between any two
feasible assignments stays in the box and satisfies \(x_a+1\le x_b\)
at each precedence. Rounding every coordinate down, or every coordinate
up, preserves these inequalities and any integral gap \(x_i-x_j\).
Rounding at the intermediate integer gaps on the segment shows that
the support of \(Z\) is an integer interval.

The midpoint of \(x\in A_{t-1}\) and \(y\in A_{t+1}\) has gap \(t\).
Its floor and ceiling thus both belong to \(A_t\). The discrete
midpoint inequality of \citet[Theorem~1.2, \(\lambda=1/2\)]{hks}
bounds \(|A_{t-1}|\,|A_{t+1}|\) by the product of the sizes of these
two rounded midpoint sets. Hence
\begin{equation}\label{eq:gap-count}
                         |A_{t-1}|\,|A_{t+1}|\le |A_t|^2 .
\end{equation}
Thus \(Z\) has a log-concave mass function. Applying
\citet[Theorem~1.1]{aamm} to \(-Z\) gives \(\Prb\{Z>\E Z-1\}\ge1/e\).
Since \(\E Z\ge0\) and \(Z\) is integral, \(\Prb\{Z\ge0\}\ge1/e>1/4\).
\end{proof}

To apply the lemma, suppose the proposal puts \(j\) before \(i\), while
a check proves that the head of \(Y_i\) precedes the head of \(Y_j\)
in \(\pi\). The proposal gives \(\bar x_i\ge\bar x_j\), including a possible
tie. Adding \(x_i<x_j\) removes every assignment with \(x_i\ge x_j\),
a constant fraction of \(\mathcal X\) by Lemma~\ref{lem:grid}.
The initial grid has at most \((q+1)^q\) points, and a renumbering of the
true ranks survives every rejection. Thus the number of proposals,
including the final one, has a deterministic upper bound
\(J_q=O(q\ln(q+1))\).

For a second sample on the same graph, suppose the records in draw order are \((\mathtt{eg},\mathtt{bc})\).
Before a check, both coordinate means on \(\{0,1,2\}^2\) are one.
The index tie puts \(\mathtt e\) first. The check in Figure~\ref{fig:audit}
adds \(x_{\mathtt b}<x_{\mathtt e}\), leaving just three of the nine pairs
\((x_{\mathtt b},x_{\mathtt e})\), namely \((0,1),(0,2),(1,2)\).

With landmark budget \(k\) and sampling scale \(H\), give each proposal
\begin{equation}\label{eq:checks}
      a=\Theta\big((q/k)(H+\ln J_q)\big)
       \qquad\text{independent checks}.
\end{equation}

\begin{algorithm}[H]
\caption{\textsc{OrderRecords}\((\mathcal I,Y,\Phi,t,a)\)}\label{alg:OrderRecords}
\small
\begin{algorithmic}[1]
\Require Incidences \(\mathcal I\), \(q\) mistake records \(Y\), flagged columns \(\Phi\), new-row cutoff \(t\), and \(a\) checks per order.
\Ensure A proposed record order \(\sigma\) and its ordered landmark indices \(T\).
\State Start with all rank assignments \(\mathcal X=\{0,\ldots,q\}^q\).
\Loop
  \State Order the records by increasing mean rank in \(\mathcal X\), with ties by record index, to get \(\sigma\).
  \State Choose the \hyperref[alg:Landmarks]{landmarks} \(T\) in this order using \(\Phi\) and \(t\).
  \State Draw \(a\) indices independently and uniformly from \([q]\) with replacement.
  \State \hyperref[alg:Check]{Check} the indices in draw order up to the first rejection. If all pass, \Return \((\sigma,T)\).
  \State For the certified pair \((i,i')\), keep only assignments with \(x_i<x_{i'}\) in \(\mathcal X\).
\EndLoop
\end{algorithmic}
\end{algorithm}

Conditional on \(q\), the monitor slots, the check indices for every
proposal, and the references can all be drawn in advance, independently
of one another and of the record identities. For every fixed record tuple,
the fitted order and its reference tests miss at most \(2k\) record
positions except with probability \(e^{-\Omega(H)}\).

\begin{proof}
By Lemma~\ref{lem:grid}, each rejection removes at least a quarter of the
remaining assignments. Thus \(z\) rejections imply \((4/3)^z\le(q+1)^q\).
Since \(\ln(4/3)\ge1/4\), take \(J_q=1+\lceil4q\ln(q+1)\rceil\) and
\(a=\lceil(q/k)(10H+\ln J_q)\rceil\). Conditional on the history,
a proposal with more than \(k\) rejecting indices passes with probability
at most \(e^{-ak/q}\le e^{-10H}/J_q\). Summing over proposals gives
\(e^{-10H}\).

To bound the errors from the reference test, fix the records, monitors,
and fitted order before revealing the reference draws. Each neighbor
still has probability \(1/d\) per draw. For a recorded
cell among the highest \(t\) neighbors of its column, one reference
outranks or ties its row with probability at most \(t/d\). Applying Markov's
inequality to \(2^{N_v(u)}\), where \(N_v(u)\) counts real references
tying or outranking row \(u\) in column \(v\), gives
\(\Prb\{N_v(u)\ge m\}\le \exp(jt/d-m\ln2)\).
Linearity of expectation and another application of Markov show that
more than \(k\) such records escape the reference test with probability
at most \((q/k)\exp(jt/d-m\ln2)\le e^{-10H}\). Indeed,
the cutoff and reference budgets give \(t/d\le1/(c^3r)\),
\(m\ge j/(16cr)\), and \(j\ge c^3rH\). Since \(\ln2\ge1/2\), their
combined exponent is at most \((1-c^2/32)H\le-11H\),
while \(q/k\le dq/n\le e^H\) because \(k\ge n/d\).

Every missed record either rejects the fitted order or belongs to these
highest \(t\) neighbors and fails the reference test. Average the
reference bound over the fitted order, then add the probability of
accepting an order with more than \(k\) rejecting indices. Given the
record tuple, the chance of missing more than \(2k\) occurrences is at
most \(2e^{-10H}\), even when the occurrences share references.
\end{proof}

\subsection{What the records say about unsampled edges}\label{sec:sampling}
Fix the current edges \(F\), their predicted directions, and the hidden
order. Let \(B\ne\varnothing\) be the set of wrongly predicted edges.
Draw \(n\) edges independently and uniformly from \(F\) with replacement
and keep each draw whose prediction is wrong. Let \(Q\) be the number
kept and \(Y_i\) the edge in the \(i\)th kept position. Conditional on
\(Q=q\) of positive probability, \(Y=(Y_1,\ldots,Y_q)\) consists of
independent uniform draws from \(B\) with replacement by \eqref{eq:records}.

How many wrong edges can a set contain if it contains few of these
records? In Figure~\ref{fig:example}, the records are
\((\mathtt{bc},\mathtt{bc},\mathtt{eg})\). Both \(\{\mathtt{bc}\}\) and
\(\{\mathtt{bc},\mathtt{fg}\}\) hit exactly the positions \(\{1,2\}\),
even though the second set contains one more wrong edge. On a finite
set \(\Omega\), the \emph{trace} of \(C\subseteq\Omega\) on a tuple
\(z=(z_1,\ldots,z_m)\) is \(\operatorname{tr}_z(C)=\{i\in[m]:z_i\in C\}\).
Repeated entries occupy separate positions.

\noindent\begin{minipage}{\linewidth}
\begin{lemma}\label{lem:double}
Fix a probability distribution \(\mu\) on a finite set \(\Omega\) and a
family \(\mathcal C\subseteq2^\Omega\). Draw \(X=(X_1,\ldots,X_v)\)
independently from \(\mu\) with replacement, where \(v\ge1\) is an integer.
Assume \(\bigl|\{\operatorname{tr}_z(C):C\in\mathcal C\}\bigr|\le P\)
for every \(z\in\Omega^{2v}\), where \(P\ge1\) is an integer.
For any integer \(k\ge0\) and real \(s\ge0\),
with probability at least \(1-e^{-s}\) over \(X\),
\[
  \forall C\in\mathcal C,\qquad |\operatorname{tr}_X(C)|\le k
  \quad\Longrightarrow\quad
  \mu(C)=O\!\left(\frac{k+\ln(2P)+s}{v}\right),
\]
where \(\mu(C)=\Prb_{x\sim\mu}\{x\in C\}\) and the constant is absolute.
\end{lemma}
\begin{proof}
Give every point label zero and predict \(\mathbf 1\{x\in C\}\).
The true error is \(\mu(C)\), and the observed number of errors is
\(|\operatorname{tr}_X(C)|\). On any \(2v\) inputs the possible prediction
vectors are precisely the indicators of the at most \(P\) distinct traces.
Thus the relative deviation bound of \citet[Corollary~3]{cgm}, with
empirical error multiplier \(2\), gives simultaneously for all \(C\in\mathcal C\),
with probability at least \(1-e^{-s}\),
\[
  v\mu(C)\le 2|\operatorname{tr}_X(C)|+8\bigl(\ln(4P)+s\bigr).
\]
At most \(k\) hits contribute at most \(2k\) to the right-hand side, and
\(\ln(4P)\le2\ln(2P)\).
\end{proof}
\end{minipage}\par

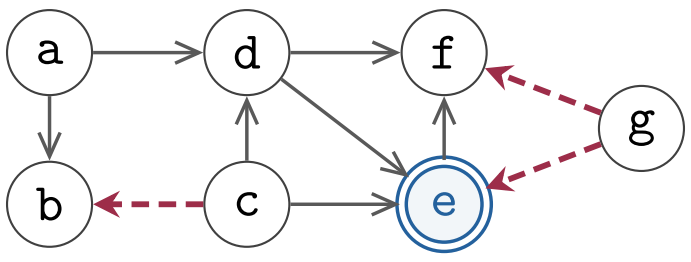
\begin{figure}[H]
\centering\small
\begin{tikzpicture}[x=.9cm,y=.85cm,
  example vertex e/.style={draw=knownblue,text=knownblue,fill=knownblue!6,
    double=white,double distance=1.1pt,line width=.65pt}]
  \examplevertices
  \exampleedges{guess}{a/b,c/d,d/e,e/f,a/d,c/e,d/f}
  \exampleedges{wrong}{c/b,g/e,g/f}
\end{tikzpicture}
\caption{\(Y=(Y_1,\ldots,Y_Q)\) lists the sampled mistakes in draw
order, including repeats. In the run of Figure~\ref{fig:example}, the
third record came from draw 5. Revealing
\(\textcolor{knownblue}{Y_3}=\mathtt{eg}\) identifies its guessed
head \(\mathtt e\), circled in blue. Given only \(Q=3\) and this
revealed value, \(\textcolor{testochre}{Y_1}\) and
\(\textcolor{testochre}{Y_2}\) are independent uniform draws with
replacement from the three dashed edges.}\label{fig:positions}
\end{figure}

The algorithm chooses landmarks after seeing the records. For the
analysis, first fix which positions to reveal. Given \(Q=3\), suppose
we choose position 3 in advance and reveal only \(Y_3=\mathtt{eg}\),
as in Figure~\ref{fig:positions}. The other two records remain
independent draws, so Lemma~\ref{lem:double} applies to any family
determined by \(Y_3\). Learning in addition that this was the
\emph{first} occurrence of \(\mathtt{eg}\) would rule that edge out
at both earlier positions.

Given \(Q=q\), we can fix the monitor list and the reference draws
independently of the records. For any proposed record and monitor orders,
write \(A\) for the candidate in \eqref{eq:rule}. Its first two tests keep
edges in flagged columns or marked rows. Its third test keeps an edge
when fewer than \(m\) real references tie or outrank its row.
Each chosen landmark must cover at least \(t+1\) previously uncovered
rows. With \(R\) rows in total this permits at most \(R/(t+1)\)
landmarks. In our application \(R\le3n\) and \eqref{eq:pars2} gives
\((t+1)k\ge3n\).

\noindent\begin{minipage}{\linewidth}
\begin{lemma}\label{lem:sample}
Let \(Y_1,\ldots,Y_q\) be independent uniform draws with replacement
from the nonempty set \(B\) of wrongly predicted edges. Fix the new-row
cutoff \(t\), the reference cutoff \(m\), one list of \(\ell\) monitors
shared by all columns, and the \(j\) references in each column, including
any blanks. Let \(R\) be the number of rows. Take a positive integer
\(k\ge R/(t+1)\) as a landmark budget and suppose \(q\ge2k\).

For each \(s\ge0\), with probability at least \(1-e^{-s}\) over the
records, the following implication holds for every edge set \(A\) kept
by \eqref{eq:rule}, simultaneously over all orders of the records and monitors.
\begin{equation}\label{eq:threshold}
 \underbrace{\bigl|\{i\in[q]:Y_i\notin A\}\bigr|}_{\text{missed record positions}}
 \le 2k \quad\Longrightarrow\quad
 \underbrace{\frac{|B\setminus A|}{|B|}}_{\text{fraction of wrong edges missed}}
    = O\!\left(\frac{(k+\ell)\ln\!\big(q(j+1)/k\big)+s}{q}\right).
\end{equation}
\end{lemma}
\end{minipage}\par
\begin{proof}
\emph{Apply Lemma~\ref{lem:double} with the landmark positions fixed.}
Write \(\mathcal G(N,h)=\sum_{i=0}^h\binom Ni\), with \(\binom Ni=0\)
for \(i>N\). There are \(M=\mathcal G(q,k)\) subsets of at most \(k\)
record positions. Fix one such subset \(\textcolor{knownblue}{I}\) in
advance and reveal its records. Use their columns as landmarks in every
possible order and allow every permutation of the fixed monitors.
The resulting family \(\mathcal C_I\) of missed sets \(B\setminus A\)
is determined by the revealed records. Each of the
\(\textcolor{testochre}{v=q-|I|}\ge q/2\) other records is still an
independent uniform draw from \(B\) with replacement.

Let \(P\) be the largest number of traces of \(\mathcal C_I\) on
a \(2(q-|I|)\)-tuple of edges of \(B\), over all such tuples, choices
of \(I\), and revealed values. If a candidate \(A\) misses at most \(2k\) of all \(q\)
records, its missed set \(C=B\setminus A\) contains at most \(2k\)
unrevealed records. Applying Lemma~\ref{lem:double} with hit budget
\(2k\) and confidence parameter \(s+\ln M\), we get \(|C|/|B|=O((k+\ln(2MP)+s)/q)\) for every such
\(C\in\mathcal C_I\), except with conditional probability \(e^{-s}/M\).

Average over the revealed records, then take a union bound over the
\(M\) choices of \(I\). With probability at least \(1-e^{-s}\), the
bound holds for all choices at once. We may now take \(I\) to be the
positions the algorithm actually chose as landmarks. Its missed set
belongs to that family, even though it used the whole sample to choose
the positions. This is the fixed-index argument in the proof of the
Littlestone--Warmuth compression bound \citep[Theorem~5]{fw}.

\smallskip\noindent\emph{Count the traces.}
A strict homogeneous linear test on \(N\) fixed vectors in
\(\mathbb R^h\) has at most \(\mathcal G(N,h)\) distinct traces as its
coefficients vary. Homogeneous halfspaces have VC dimension \(h\), so
this follows from the Sauer--Shelah--Perles bound \citep{sauer,shelah}.
Both statements appear in \citet[Theorem~9.2 and Lemma~6.10]{ssbd}.

For each column, encode incidence with a monitor as \(+1,-1,0\) for
wrong, correct, or absent. Weight the coordinates by descending powers
of two in the proposed order. The sum is positive exactly when the first
incident monitor is wrong. Row marks use the same test on the landmark
coordinates, padded with zeros to length \(k\). To compare two rows,
give each a distinct offset in \((0,1)\) increasing with its public
tie-breaking priority, then subtract the binary number formed by its
ordered landmark bits. Comparing two scores uses at most \(k\) bit
differences and one offset difference. The same linear test applies
at every reference slot. A real reference ties or outranks the test
row exactly when the test row does not strictly outrank it. Taking the
complement preserves the trace count. Blanks never count.

Fix \(I\) and any \(2v\) wrong edges, allowing repetitions. Their
column flags use at most \(2q\) linear tests in dimension \(\ell\),
and their row marks use at most \(2q\) tests in dimension \(k\),
since \(v\le q\). Comparing each edge to its \(j\) references uses
at most \(2qj\) tests in dimension \(k+1\). Together these outcomes
determine exactly which positions belong to \(B\setminus A\) by
\eqref{eq:rule}. The number of traces therefore satisfies
\[
 P\le \mathcal G(2q,\ell)\,\mathcal G(2q,k)\,\mathcal G(2qj,k+1).
\]

To evaluate the bound, for \(0<x\le1\) the binomial theorem gives
\begin{equation}\label{eq:growth}
 \mathcal G(N,h)\le x^{-h}(1+x)^N\le x^{-h}e^{Nx},
\end{equation}
since \(x^{i-h}\ge1\) for \(i\le h\). Apply \eqref{eq:growth} to
the three factors bounding \(P\) and to \(M=\mathcal G(q,k)\),
the number of choices of landmark positions. With \(x=k/[q(j+1)]\),
their logarithms sum to at most
\[
 (3k+\ell+1)\ln(1/x)+(5+2j)qx
 \ \le\ (3k+\ell+1)\ln(1/x)+5k .
\]
Substituting this bound on \(\ln(MP)\) into the missed-fraction
bound above gives \eqref{eq:threshold}, since \(k\ge1\) and \(1/x\ge2\).
\end{proof}

Averaging over the fixed arrays preserves the failure bound at count
\(q\). The probability of both observing that count and failing is at
most \(\Prb(Q=q)e^{-s}\), so \(s\) may be chosen separately for each
count.

\subsection{Completing the restriction bound}\label{sec:cut-cost}
\phantomsection\label{alg:BuildCandidate}For an active list \(Y\), first
\hyperref[alg:FlagColumns]{flag the columns} with \(\ell\) monitor draws.
Run \(\algcall{OrderRecords}{\mathcal I,Y,\Phi,t,a}\) and use its final
landmarks to mark the rows and rank them as in \eqref{eq:rule}. Then draw
\(j\) independent references with replacement at each column, independently
across columns and of the fitted order. Each neighbor has probability
\(1/d\) per draw and the rest is blank. These flags, marks and references
give the candidate \(C\) in \eqref{eq:rule}, with reference cutoff \(m\).

A candidate can include correctly predicted edges, since a flagged
column contributes all its edges. The size test decides whether to return
that candidate or start a fresh attempt. An inactive record count ends
the call immediately. All attempts share the comparison cache.

\begin{algorithm}[H]
\caption{\textsc{Cut}\((F,P,r,S)\)}\label{alg:Cut}
\small
\begin{algorithmic}[1]
\Require Edges \(F\ne\varnothing\), guesses \(P\), shrink factor \(r\ge2\), and mistake allowance \(nS\), under \eqref{eq:density-floor}.
\Ensure A set \(A\subseteq F\) of at most \(|F|/r\) edges to revisit.
\State Form the row and column blocks of capacity \(\lfloor d\rfloor\), where \(d=|F|/n\), and set \(k\) by \eqref{eq:pars2}.
\For{up to \(|F|\) independent attempts}
  \State Compare \(n\) independent uniform draws from \(F\) with replacement. Keep the mistakes in draw order as \(Y\).
  \State \textbf{if} the record count \(|Y|\) is inactive \textbf{then} \Return \(\varnothing\).
  \State Form the \hyperref[alg:BuildCandidate]{candidate} \(C\) from \(Y\) using \eqref{eq:rule}.
  \State \textbf{if} \(|C|\le |F|/r\) \textbf{then} \Return \(C\).
\EndFor
\State \Return \(\varnothing\).
\end{algorithmic}
\end{algorithm}

\begin{samepage}
\begin{lemma}\label{lem:cut}
Let \(F\) be a nonempty set of allowed edges on \(n\) vertices and
let \(P\) predict a direction for each edge. Choose a shrink factor
\(r\ge2\) and a mistake allowance \(nS\), with \(S\ge0\). Assume the
edge density \(d=|F|/n\) meets the cutoff in \eqref{eq:density-floor}.
On every run, \(\textnormal{\textsc{Cut}}(F,P,r,S)\)
(Algorithm~\ref{alg:Cut}) returns a set \(A\subseteq F\) of edges
to revisit, with \(|A|\le |F|/r\).

For any fixed hidden order, let \(B\) be the edges on which \(P\)
points from the later endpoint to the earlier one. If their number
\(w=|B|\) is at most \(nS\), the call uses \(O(n)\) edge comparisons in
expectation. Its missed mistakes are the edges in \(B\setminus A\), and
their expected number satisfies
\begin{equation}\label{eq:cut}
 \E\bigl[|B\setminus A|\bigr]=O\!\left(n r^2\ln^2(2+r+w/n)\right).
\end{equation}
The expectations are over the randomness of the call, and the constants are absolute.
\end{lemma}
\end{samepage}

\begin{proof}
The size test accepts only sets of at most \(|F|/r\) edges, and an
empty return meets the same bound. For the two expectations fix the
hidden order and assume \(w\le nS\). If \(w=0\), the first \(n\) draws
find no mistakes and the call ends. Assume \(w>0\).

\noindent\emph{Cost of one attempt.}
Sampling costs at most \(n\) comparisons, and the final flag and mark
queries cost at most one per column or row, at most \(6n\) altogether.
For an active count \(q\), the expected number of monitor incidences
read at the record columns is at most \(q\ell d/(3n)\), since each
monitor hits a given row with probability \(1/(3n)\). There are at most
\(aJ_q\) order checks. We will also need the expected number of flags,
at most \(\ell w/(3n)\), since each flag requires a wrong incidence.
The budgets give
\begin{equation}\label{eq:work-local}
 q\ell d/(3n)=O(n),\qquad aJ_q=O(n),\qquad
 \ell w/(3n)\le n/(16r).
\end{equation}
To check them put \(K=(1+S)r\ln(4+n)\), so \(d\ge K^4\).
Activity means \(4k<q\le2n(1+S)/d\). Together with
\(k\ge3c^3nr/d\) from the choice of landmark budget, this gives \(1+S>6c^3r\).
Thus \(k<q\le nK/d\), \(q/k\le K\), and \(S,16r\le K\).
Since \(q,d,r\le n\), we have \(H\le6\ln(4+n)\) and
\(\ell\le2c^2krH\le kK\). Also \(J_q=O(q\ln(4+n))\), so
\eqref{eq:checks} gives \(a=O((q/k)\ln(4+n))\).
The three left sides of \eqref{eq:work-local} are consequently bounded
by \(nK^3/(3d)\), \(O(nK^4/d)\), and \(nK^2S/(3d)\), respectively.
This proves \eqref{eq:work-local} and the \(O(n)\) cost of one attempt.

\smallskip\noindent\emph{Chance of a retry.}
Fix an active record tuple, write \(C\) for the candidate before
the size test, and first suppose \(w\le ne^H\). Flagged columns contribute expected size at most \(d\ell w/(3n)\).
To count marked rows put \(\theta=3n/(128kr)\). The at most \(k\)
chosen landmarks with at most \(\theta\) wrong cells each can mark at
most \(k\theta\) rows altogether. A record column with \(w_v>\theta\)
wrong cells remains eligible only if every monitor misses all \(w_v\)
wrong rows. Summing over all such columns, the expected number of
additional marks is at most
\(\sum_{v:w_v>\theta}w_v e^{-\ell w_v/(3n)}\le we^{-\ell\theta/(3n)}\).
Each marked row adds at most \(d\) edges.

For the reference test, fix the fitted order and append one independent
draw from the same padded column law as the \(j\) references. Among the
\(j+1\) positions, at most \(m\) real entries have fewer than \(m\)
other real entries tying or outranking them. By exchangeability the last
position is such an entry with probability at most \(m/(j+1)\).
Each neighbor has mass \(1/d\), so the expected number of selected cells
is at most \(dm/(j+1)\) per column. Adding the three contributions gives
\[
 \E|C|\le d\left(\frac{\ell w}{3n}+k\theta+
           we^{-\ell\theta/(3n)}\right)+3nd\,\frac{m}{j+1}
       \le\frac{nd}{4r}.
\]
Here \(k\theta=3n/(128r)\), \(\ell\theta/(3n)\ge32H\),
\(we^{-32H}\le n/(128r)\), and rounding the reference cutoff gives
\(m/(j+1)\le1/(8cr)\). Markov's inequality now bounds the chance of a retry by \(1/4\).

Put \(\mu=w/d=\E Q\). Call \(q\) typical if \(\mu/2\le q\le2\mu\).
The binomial tail bound gives \(\Prb\{Q\text{ atypical}\}\le2e^{-\mu/8}\),
and a typical active count satisfies
\begin{equation}\label{eq:typ}
             w\le 2dq\le ne^H,\qquad H\le\ln(16c+r+4w/n).
\end{equation}
If \(w\le16cn\), every active count satisfies \(w\le ne^H\).
Otherwise \(\mu>16c\) since \(d\le n\), so atypical counts have probability
below \(1/4\). Inactive counts end the call. Thus in either case the
unconditional retry probability is at most \(1/2\).

\smallskip\noindent\emph{Mistakes on a completed attempt.}
On a typical active count, \(q>4k\). There are \(R\le3n\) rows
and \((t+1)k\ge3n\), so \(R/(t+1)\le k\).
The order checks and the reference test together leave at most \(2k\)
missed records except with probability \(2e^{-10H}\).
Apply Lemma~\ref{lem:sample} with \(s=10H\) at this count. Except on
an event of total probability \(3e^{-10H}\), the number of missed edges
is at most
\[
 O\!\left(\frac{w}{q}\big[(k+\ell)\ln(q(j+1)/k)+H\big]\right)
       =O(nr^2H^2).
\]
Indeed \(q/k\le e^H\), \(j=O(rH)\), \(r\le e^H\) and
\(\ell=O(krH)\), so the bracket is \(O(krH^2)\). Typicality gives
\(w/q\le2d\), and \(kd=O(nr)\). The exceptional event adds at most
\(3we^{-10H}\le3n\) in expectation.

A typical inactive count must satisfy \(q\le4k\), since \(q\le2w/d\)
is below the upper cutoff. Its empty return loses \(w\le2dq\le8kd=O(nr)\)
mistakes. All atypical counts together contribute at most
\(2we^{-w/(8d)}\le16d\le16n\).
Give a retry zero loss. By \eqref{eq:typ}, the unconditional
expected loss of one attempt is then \(O(nr^2\ln^2(2+r+w/n))\).

Each fresh attempt is reached with at most half the probability of
its predecessor. Summing the work and the charged loss over attempts
multiplies both bounds by at most two. If all \(|F|\) attempts retry,
the final empty return adds at most \(2^{-|F|}w\le1\) expected mistake.
\end{proof}

For instance, when \(w=O(n)\), the logarithm in \eqref{eq:cut} depends
only on \(r\) up to an absolute constant. This is what allows a single
public upper bound \(nS\) to serve batches with very different mistake counts.

\section{Selecting edges and refitting their directions}\label{sec:weights}
The cut needs a prediction with a known mistake allowance. To produce
one, we alternate two operations. \textsc{Select} keeps the guesses
fixed and chooses a smaller set of edges to revisit. \textsc{Refit}
keeps that edge set fixed and changes its guesses. Both use a search
for a set that has small weight among \emph{all edges} and contains
most of the weight on \emph{mistakes}. We can sample an edge from public
weights. To sample a mistake, we also compare the proposed edge and
keep it only when the guess is wrong.

For the original vertex count \(n\), set \(L=\lfloor\log_2 n\rfloor+1\).
A search gets \(s_0=\Theta(L)\) attempts, a fixed integer multiple of \(L\).
Write \(\eta=e^{-s_0}\) for the failure allowance of one test and
\(\delta=2^{-s_0}\) for the larger allowance used across the algorithm.
Choose the multiplier large enough that \(n^2\delta\le1\). Even a cost
of \(n^2\) on an event of probability \(\delta\) then contributes at
most one comparison in expectation.

\subsection{Fitting an order to sampled comparisons}
Let \(\Omega\) be a finite set, fix a family \(\mathcal C\subseteq2^\Omega\),
and let \(\mu\) be a distribution on \(\Omega\). Draw \(X=(X_1,\ldots,X_m)\)
independently from \(\mu\) with replacement. Write
\(\widehat\mu(C)=|\operatorname{tr}_X(C)|/m\) for the observed fraction
in \(C\). As in Lemma~\ref{lem:double}, let \(P_m\ge1\) bound the number
of distinct traces on every \(2m\)-tuple. The one-sided relative deviation
bound of \citet[Corollary~1, Eq.~(13)]{cgm} gives, with probability at
least \(1-\eta\) for \(0<\eta<1\),
\begin{equation}\label{eq:uniform-fit}
 \mu(C)-\widehat\mu(C)\le
 2\sqrt{\frac{\mu(C)}{m}\ln\frac{4P_m}{\eta}}
 \qquad\text{for every }C\in\mathcal C .
\end{equation}
The indicator of \(C\) has true and empirical errors \(\mu(C)\) and
\(\widehat\mu(C)\) with all labels zero. The expected trace count in the
cited bound is at most \(P_m\) by hypothesis.

We use this bound to distinguish an observed fraction at most \(\alpha\)
from a true fraction at least \(\beta\). Write \(\Delta=\beta-\alpha\)
for the gap, where \(0\le\alpha<\beta\le1\). Suppose membership is
determined by one common linear functional in dimension \(d\ge1\),
with at most \(v\ge1\) tests per observation. Use a validation sample of size
\begin{equation}\label{eq:validation-size}
 m_{\rm val}(d,v;\alpha,\beta,\eta)
 =\Theta\!\left(\frac{\ln(2/\eta)+d\ln(2v/\Delta^2)}{\Delta^2}\right).
\end{equation}
With a sufficiently large absolute multiplier, every set of observed
fraction at most \(\alpha\) has true mass less than \(\beta\),
simultaneously with probability at least \(1-\eta\).

\begin{proof}
There are at most \(P_m=\mathcal G(2mv,d)\) traces. Take
\[
 m=\left\lceil\frac{128}{3\Delta^2}
       \big[\ln(2/\eta)+d\ln(256v/\Delta^2)\big]\right\rceil .
\]
Applying \eqref{eq:growth} with \(x=\Delta^2/(256v)\) gives
\(\ln P_m\le d\ln(256v/\Delta^2)+m\Delta^2/128\).
Since \(\ln(4/\eta)\le2\ln(2/\eta)\), it follows that
\(\ln(4P_m/\eta)\le7m\Delta^2/128<m\Delta^2/4\).
As \(\mu(C)\le1\), the right side of \eqref{eq:uniform-fit} is
strictly below \(\Delta\). Thus \(\widehat\mu(C)\le\alpha\) implies
\(\mu(C)<\alpha+\Delta=\beta\).
\end{proof}

\phantomsection\label{alg:Fit}Given an edge distribution \(\mu\) and a target
mistake fraction \(0<\varepsilon<1\), \(\textsc{Fit}(\mu,\varepsilon)\)
draws \(m_{\rm val}(n,1;0,\varepsilon,e^{-s_0})\) edges independently
from \(\mu\) with replacement. It compares them and returns the
lexicographically first vertex order consistent with all the answers.
Such an order exists because the hidden order is consistent.

\noindent\begin{minipage}{\linewidth}
\begin{lemma}\label{lem:fit-sample}
Fix a distribution \(\mu\) on the allowed edges and \(0<\varepsilon,\eta<1\).
Draw \(m_{\rm val}(n,1;0,\varepsilon,\eta)\) edges independently from \(\mu\)
with replacement and compare them. Except with probability \(\eta\),
every order consistent with the answers has mistake probability less
than \(\varepsilon\) on a fresh edge from \(\mu\). The sample size is
\(O_\varepsilon(n+\ln(1/\eta))\).
\end{lemma}
\begin{proof}
Let \(r_u\) be the rank of vertex \(u\) in a proposed order.
An edge with true order \(u<_\pi v\) is a mistake exactly when
\(r_u-r_v>0\). Thus a single rank vector in \(\mathbb R^n\) determines
the mistake set by one linear test per edge. A consistent order has
observed mistake fraction zero. Apply the validation bound just proved
with \(d=n,\ v=1,\ \alpha=0,\ \beta=\varepsilon\). With probability
at least \(1-\eta\), every such order has true mistake fraction less
than \(\varepsilon\). Formula~\eqref{eq:validation-size} gives the
stated sample size.
\end{proof}
\end{minipage}\par\smallskip

\subsection{Generating weighted examples with edge comparisons}
The following two operations produce samples from a target set even
when membership is learned only by a comparison. Throughout these two
operations \(g=|F|>0\) is the number of edges from which we can draw.
The target \(B\subseteq F\) is specified by a test on the answer.
The public threshold \(k>0\) is the accepted weight we aim for.
Each operation uses the logarithmic retry budget \(s_0\) and a
one-test failure allowance \(\eta=e^{-s_0}\).

\paragraph{Setting the scale.}\label{alg:Scale}
The input to \(\textsc{Scale}(F,k,w)\) is a rule \(w(e,y)\) giving the
weight of an edge with answer \(y\). This weight is positive on the
target \(B\) and zero elsewhere. If \(y_e\) is the true answer at \(e\),
a multiplier \(u\) gives total weight
\(Z(u)=\sum_{e\in F}\min\{1,u\,w(e,y_e)\}\). We seek a scale for which
\(k\le Z(u)\le2k\).

Use a sample size \(s\) equal to a sufficiently large fixed multiple of
\((g/k)(s_0+1)\), rounded up. Draw \(s\) edges independently and uniformly
from \(F\) with replacement. Read
their answers and write \(b_i=w(e_i,y_i)\) at draw \(i\). Return the
smallest \(u>0\) for which \((g/s)\sum_i\min\{1,ub_i\}=3k/2\), or
\textsc{Failure} if none exists. This is a piecewise linear equation
in \(u\), so solving it needs only the sampled weights.

When \(|B|\ge2k\), the procedure returns a scale with \(k\le Z(u)\le2k\)
except with probability \(2\eta\).

\begin{proof}
Recall the tail rate \(\rho(x)=1-x+x\ln x\).
Take the multiplier \(1/\min\{\rho(5/4),2\rho(7/8)\}\).
The true sum increases continuously from zero to
\(|B|\), so there are fixed scales with sums \(k\) and \(2k\).
At these scales the expected sample sums before multiplying by \(g/s\)
are \(sk/g\) and \(2sk/g\).
The tail bounds with multipliers \(5/4\) and \(7/8\)
put their estimates strictly below \(5k/4\) and strictly above \(7k/4\),
respectively, except with probability \(2\eta\). On that event an
empirical root exists, and monotonicity places every root between the
two fixed scales.
\end{proof}

\paragraph{Drawing a batch.}\label{alg:Batch}
The input to \(\textsc{Batch}(F,t,\chi,k,v)\) gives each edge a public
proposal probability \(t_e\), tests membership in the target by
\(\chi(e,y_e)\), and asks for \(v\ge1\) target edges. Use a fixed budget
of \(\Theta(1+(g/k)(v+s_0))\) independent proposals.
For each, draw an edge \(e\) uniformly from \(F\) with replacement
and flip a fresh coin of success probability \(t_e\). On a success,
read the answer and append \(e\) if the target test passes. A failed
coin uses one proposal and no comparison. Return the first \(v\)
accepted edges in order, including repeats, or \textsc{Incomplete}
if the budget runs out first.

Write \(Z=\sum_{e\in B}t_e\). If \(Z\ge k\), the batch completes with
probability at least \(1-\eta\). Whenever \(Z>0\), conditional on
completion its entries are independent draws with replacement from the
distribution on \(B\) with \(D(e)=t_e/Z\).

\begin{proof}
Take \(\lceil(g/k)(2v+s_0/\rho(1/2))\rceil\) proposals.
Each accepts \(e\in B\) with probability \(t_e/g\). For \(Z\ge k\)
the expected number of acceptances is at least \(2v+s_0/\rho(1/2)\).
Half that mean fills the batch, so the lower-tail bound is at most
\(e^{-s_0}=\eta\). For \(Z>0\) one may draw the acceptance indicators
first and then draw each accepted edge independently from \(D\).
Completion depends only on the indicators. At \(Z=0\) it is impossible.
\end{proof}

\subsection{Finding mistakes in a set of small weight}
Each edge \(e\in F\) has a public weight \(a_e\in(0,1]\). Write
\(a(C)=\sum_{e\in C}a_e\) and \(A=a(F)\ge2n\). We seek a set of
small weight that captures most of a distribution \(D\) supported on
the wrong guesses of \(P\). Fix one small absolute fraction \(\alpha\)
for its two acceptance tests. A candidate may retain at most the fraction
\(\alpha\) of all edge weight and miss at most the fraction \(\alpha\) of the
held-out records.

Direct the edges according to \(P\). At each vertex, split its outgoing
edges into rows and its incoming edges into columns. Scan in public
order, starting a new list when the next edge would put the weight
above \(d=A/n\). Each list except the last at its vertex weighs more
than \(d-1\ge d/2\), since each edge weighs at most one. Thus each
side has at most \(A/(d/2)+n=3n\) lists, each with its vertex's rank.
A draw from a column's \emph{padded law} returns an
incident edge \(e\) with probability \(a_e/d\) and a blank with the
remaining probability.

Give each column a sufficiently large fixed number \(j\) of references.
Write \(h\) for its number of flag probes. A search uses \(q=\Theta(n/d)\)
training records. Choose its
multiplier large compared with \(j\), then \(h\) large compared with
that multiplier. Search and fitting share a tolerance \(\gamma>0\) for
the fraction of weight on wrong guesses, chosen so that \(h\gamma\) is small.
The input \(Y\) consists of independent mistake records drawn from \(D\)
with replacement. Use the first \(q\) for training and reserve the next
\(v_{\rm test}=\Theta(q+s_0)\) to test coverage with failure allowance
\(\eta=e^{-s_0}\). The full batch has length
\(\nu(A)=q+v_{\rm test}=\Theta(n^2/A+s_0)\).

In each column, draw its probes and references from the padded law,
independently with replacement within and across columns and independently
of \(Y\). Flag the column if comparing any real probe reveals a wrong
guess. A real reference supplies its row without a comparison.
A blank fills its slot in either sample.

Visit the column of each training record. A flagged column includes no
edges. At each unflagged visit, include each incident edge \(e\)
independently with probability \(a_e\), using fresh coins on repeat
visits. Compare the included edges and mark the row of each mistake.
A row's bit for this visit is one if its edge was included, zero otherwise.

For a permutation \(\sigma\) of the training positions, read each
row's bits in that order. Zero outranks one at the first difference,
and identical strings tie. The candidate \(C_\sigma\) keeps every edge
in a flagged column or marked row. It also keeps an edge if its row
strictly outranks every real reference row in its column. This last
test keeps all edges in a column of blank references. To test a
candidate's coverage, count missed held-out positions, including repeats.
\begin{algorithm}[H]
\caption{\textsc{WeightedSearch}\((F,P,a,Y)\)}\label{alg:WeightedSearch}
\small
\begin{algorithmic}[1]
\Require Edges \(F\), guesses \(P\), weights \(a\) of total \(A\ge2n\), and \(\nu(A)\) mistake records \(Y\).
\Ensure An edge set of weight at most \(\alpha A\), or \textsc{Retry}.
\State From each padded column law draw \(h\) probes and \(j\) references with replacement.
\State Flag columns with a wrong probe. Use the first \(q\) records to mark rows.
\For{training orders \(\sigma\) with \(a(C_\sigma)\le\alpha A\), in lexicographic order}
  \State \textbf{if} \(C_\sigma\) misses at most a fraction \(\alpha\) of the test records \textbf{then} \Return \(C_\sigma\).
\EndFor
\State \Return \textsc{Retry}.
\end{algorithmic}
\end{algorithm}

\noindent\begin{minipage}{\linewidth}
\begin{lemma}\label{lem:wsearch}
Let \(F\) be a set of edges on \(n\) vertices, with predicted
directions \(P\) and public weights \(0<a_e\le1\). Put
\(a(C)=\sum_{e\in C}a_e\) and \(A=a(F)\ge2n\).
Let \(B\) be the set of wrong guesses, assume \(a(B)\le\gamma A\)
for a sufficiently small absolute \(\gamma>0\), and fix any
distribution \(D\) supported on \(B\).
One attempt of \textnormal{\textsc{WeightedSearch}} uses
\(O(n^2/A+s_0)\) independent draws from \(D\)
with replacement and \(O(n)\) additional expected edge comparisons,
where \(s_0\) is the retry budget. It returns a set with probability
\(\Omega(1)\) and otherwise returns \textnormal{\textsc{Retry}}.
Every returned set \(C\) has \(a(C)\le\alpha A\). The probability of
returning a set that misses at least one sixth of the mass of \(D\)
is at most \(\eta=e^{-s_0}\).
\end{lemma}
\end{minipage}\par
\begin{proof}
Fix \(\alpha=1/8\) for both acceptance tests and take \(s_0=32L\) throughout.
Since \(n<2^L\), this gives
\(n^2\delta\le1\) and \(\eta\le e^{-32}\).
For the probes and training records, take \(s=1024\), \(j=4s\),
\(K=sj\), \(h=s(K+1)\), \(q=\lceil Kn/d\rceil\), and \(\gamma=1/[s(h+1)]\).
For validation take \(v_{\rm test}=m_{\rm val}(q,j;1/8,5/32,\eta)\),
which is \(\Theta(q+s_0)\) by \eqref{eq:validation-size}.

Fix the true order of the training columns, breaking ties by occurrence
index. Denote its candidate by \(C_\pi\). If this candidate passes, the algorithm returns it or an earlier passing candidate. We bound the weight
and the missed mass of this one candidate, then check what the validation
sample guarantees for the candidate actually returned.

\smallskip\noindent\emph{Weight of \(C_\pi\).}
Write \(w_v\) for the total wrong weight at column \(v\).
Its flag probability is at most \(hw_v/d\), and it weighs at most \(d\).
All flagged columns therefore contribute at most \(h\gamma A\) in
expectation. At one training occurrence of \(v\), the expected number of
marks, counting repeats as an upper bound, is at most
\(w_v(1-w_v/d)^h\le d/(h+1)\). Indeed \((h+1)x(1-x)^h\) is the
probability of exactly one success in \(h+1\) independent Bernoulli
trials with \(x=w_v/d\), so it is at most one. Each marked row weighs at most \(d\).
Finally, among \(j+1\) independent draws from a padded column law at
most one real position strictly outranks all other real positions. By exchangeability,
the expected weight beating the \(j\) references is at most \(d/(j+1)\)
per column, including ties and blanks. Since \(A\le |F|\le n^2\), we have \(d\le n\) and hence \(q\le(K+1)n/d\).
Adding the three contributions gives
\[
 \frac{\E a(C_\pi)}{A}\le h\gamma+\frac{K+1}{h+1}+\frac3{j+1}
       \le \frac{11}{4s}.
\]

\smallskip\noindent\emph{Missed mass of \(C_\pi\).}
We use the earliest-occurrence argument of \citet[Lemma~3.5]{kps}
with the inclusion coins and padded references of this weighted search.
Call a row \emph{late} at \(v\) if no training occurrence at or before
\(v\) in true rank included its edge to that row. Its incidence bits
are zero through that prefix, so it outranks every row reached there.
If \((u,v)\) is wrong and \(u\) is unmarked, every included edge at \(u\)
went to a vertex later than \(u\), whereas \(v\) precedes \(u\).
Thus \(u\) is late at \(v\). To miss \((u,v)\), the column must be
unflagged and at least one reference there must be late.

Draw one extra edge from \(D\), independently with replacement, and
let \(v\) be its column. At an unflagged \(v\), the probability that
one padded reference is late is \(d^{-1}\sum_{e:\,\mathrm{row}(e)\ {\rm late}}a_e\),
where the sum is over edges at \(v\). The sum is exactly the expected
number of late rows reached if we give the extra occurrence fresh
inclusion coins. Different edges at a column have different rows.
At a flagged column there is no miss and the extra occurrence includes
nothing. By a union bound over the \(j\) references,
\[
 \E D(F\setminus C_\pi)\le \frac jd\,
    \E[\text{late rows reached by the extra occurrence}]
    \le \frac{3nj}{d(q+1)}\le\frac3s .
\]
For the middle inequality fix the flags. All \(q+1\) occurrences,
with their inclusion coins, are exchangeable. To reach a late row the
extra occurrence must be the unique earliest in rank among those
reaching it. For each row this has probability at most \(1/(q+1)\),
even with ties. There are at most \(3n\) rows.

\smallskip\noindent\emph{Validation and cost.}
By Markov's inequality \(C_\pi\) weighs at most \(A/8\) and misses
mass at most \(1/16\) except with probability
\(8\cdot11/(4s)+16\cdot3/s=70/s\). Conditional on such a candidate,
its held-out misses are independent Bernoulli variables of mean at
most \(1/16\). Hoeffding's inequality bounds the chance that their
fraction exceeds \(1/8\) by \(e^{-v_{\rm test}/128}\le\eta\),
since the explicit validation budget gives \(v_{\rm test}\ge128\ln(1/\eta)\)
\citep[Theorem~2]{hoeffding}. Thus \textsc{Retry} has probability at
most \(70/s+\eta<1/3\).

For accuracy of \emph{every} return, fix the flags, training and
references before inspecting the held-out draws. If \(I_i(u)\) is
row \(u\)'s bit at occurrence \(i\), its score for permutation
\(\sigma\) is \(-\sum_{i=1}^q 2^{q-i}I_{\sigma(i)}(u)\).
One linear functional in \(q\) dimensions therefore determines all
comparisons of two row scores. Membership of each edge uses at most
\(j\) such comparisons with its real references. Flags and marks are
already fixed. Thus \eqref{eq:validation-size} applies to the missed
sets with dimension \(q\), \(j\) tests per edge and thresholds \(1/8,5/32\).
Except with probability \(\eta\), every passing candidate misses less
than \(5/32<1/6\) of \(D\). The algorithm checks \(a(C)\le A/8\) directly.
Flags cost at most \(3hn\) comparisons and the training occurrences
cost at most \(qd\le(K+1)n\) in expectation. The references and
validation tests need no additional comparisons.
\end{proof}

\paragraph{Repeating a search.}\label{rule:repeat-search}
With search weights \(a\) of total \(A\), each attempt calls
\hyperref[alg:Batch]{\textsc{Batch}} for \(\nu(A)\) examples using the
caller's proposal probabilities, target test, and mass threshold.
An incomplete batch ends the search in failure. Give a complete batch
to \hyperref[alg:WeightedSearch]{\textsc{WeightedSearch}} and return its
first successful set, including an empty set. Only \textsc{Retry}
starts a fresh attempt. If all \(s_0\) attempts retry, report failure.

Under the hypotheses of Lemma~\ref{lem:wsearch}, a search takes
\(O(1)\) attempts in expectation, even for small target mass. If the
mass meets the batch threshold, it returns an accurate set except with
probability \(O(\delta)\), where \(\delta=2^{-s_0}\). Here accuracy means
missing less than one sixth of the target distribution.

\begin{proof}
Conditional on completion, the batch has the independent law required
by Lemma~\ref{lem:wsearch}. Its proof bounds the retry probability by
\(1/3\). An incomplete batch ends the search, so the expected number of
attempts is at most \(\sum_{i\ge0}3^{-i}=3/2\). Above the mass threshold,
each reached attempt has probability at most \(2\eta\) of an incomplete
batch or an inaccurate return. The chance of exhausting the retry budget
is at most \(3^{-s_0}\). In total the failure probability is at most
\(3\eta+3^{-s_0}=O(\delta)\), since \(\eta=e^{-s_0}\).
\end{proof}

\subsection{Reweighting the examples}
After each search we halve the weights of the items it \emph{hits},
then rescale and cap the weights so that they sum to one. This is the
Capped Hedge update of \citet[Algorithms~3--4]{wk} with binary losses.
Our cap may change between rounds. If each round hits at least two thirds of the
current weight, how large can a set be if its members are hit in at
most half the rounds on average?

\noindent\begin{minipage}{\linewidth}
\begin{lemma}\label{lem:halving}
Start with the uniform distribution \(p_0\) on \(N\ge1\) items.
In each of \(J\ge1\) rounds choose a set \(H_j\) with mass
\(p_j(H_j)\ge2/3\), for \(j=0,\ldots,J-1\).
Halve its weights, then rescale and cap all weights by setting
\[
  p_{j+1}(e)=\min\{c_{j+1},\lambda_j p_j(e)2^{-\mathbf1\{e\in H_j\}}\},
  \qquad \sum_e p_{j+1}(e)=1 .
\]
Here \(c_{j+1}\) is the round's cap and \(\lambda_j>0\) is the common
scale. Fix a nonempty set \(S\) with \(1/|S|\le c_{j+1}\) in every
round. If \(\sum_{j=0}^{J-1}|S\cap H_j|/|S|\le J/2\), then
\(J=O(\ln(N/|S|))\), with an absolute constant.
\end{lemma}
\end{minipage}\par
\begin{proof}
Track the geometric mean \(G_j=(\prod_{e\in S}p_j(e))^{1/|S|}\) of
the weights on \(S\). Initially \(G_0=1/N\). At every round \(G_j\)
is at most the arithmetic mean on \(S\), which is at most \(1/|S|\).
Write \(h_j=|S\cap H_j|/|S|\) for the fraction hit in round \(j\).
We show that \(G_{j+1}\ge (3/2)2^{-h_j}G_j\).

Fix round \(j\). Write \(u_e=p_j(e)2^{-\mathbf1\{e\in H_j\}}\)
for the weight immediately after halving. Its total is
\(\sum_e u_e=1-p_j(H_j)/2\le2/3\). The next distribution exists
because the sum of the clipped weights increases continuously from
zero to \(Nc_{j+1}\ge1\) as the multiplier increases. Consider the ratio
\(r_e=u_e/p_{j+1}(e)\). On every uncapped item \(r_e=1/\lambda_j\).
On a capped item \(r_e\ge1/\lambda_j\) and
\(p_{j+1}(e)=c_{j+1}\ge1/|S|\). Thus the excess above \(1/\lambda_j\)
has at least as much weight under \(p_{j+1}\) as under the uniform law
on \(S\). Adding the common baseline back gives
\[
  \frac1{|S|}\sum_{e\in S}r_e
       \le \sum_e p_{j+1}(e)r_e=\sum_e u_e\le \frac23 .
\]
The geometric mean of these ratios on \(S\) is therefore at most
\(2/3\). This mean is \(2^{-h_j}G_j/G_{j+1}\), as required.
Multiplying the resulting inequalities over the rounds gives
\[
 \frac1{|S|}\ \ge\ G_J
 \ \ge\ \frac1N(3/2)^J\,2^{-\sum_{j=0}^{J-1}h_j}
 \ \ge\ \frac1N\left(\frac{3}{2\sqrt 2}\right)^J .
\]
Since \(\sum_j h_j\le J/2\), taking logarithms gives
\(\kappa J\le\ln(N/|S|)\) with \(\kappa=\ln(3/(2\sqrt2))>0\).
For each integer \(h\ge0\), choose \(J(h)=\lceil1/\kappa\rceil(h+1)\).
Then \(J(h)\kappa\ge h+1>h\ln2\).
\end{proof}

Thus \(J(h)=\Theta(h+1)\) rounds suffice whenever \(N/|S|\le2^h\).
Any such set that fits every cap must be hit in more than half the
rounds on average over its members.
\subsection{Selecting the edges to revisit}\label{sec:select-proof}
Here \(F\) is the current set of \(g\) edges and \(P\) gives their guessed
directions. We want to retain at most \(g/R\) edges, where \(R\) is the
desired shrink factor. A public upper bound \(U\) on the mistake count
sets the number of rounds. The actual count \(w\) can be smaller.
As before, \(s_0=\Theta(L)\) is the number of attempts allowed per search.

The return has size budget \(s=g/R\) and missed-mistake allowance
\(2K_g\), where \(K_g=nR+g(s_0+1)/n\). Use the least integer \(h\ge0\)
with \(R\le2^h\) and \(\min\{U,g\}\le2K_g\,2^h\). A caller may
increase \(h\), in which case the same per-round bounds apply for
\(J(h)\) rounds. The lemma uses the least such \(h\).

Selection maintains a distribution \(p\) on all edges and proposal
probabilities \(b_e\) for sampling mistakes. In each round the
\hyperref[rule:repeat-search]{repeated search} uses weights \(a_e=sp_e\),
proposal probabilities \(b_e\), target test \(y\ne P(e)\), and
mass threshold \(K_g\). To rescale \(b\), give \textsc{Scale} the target
\(K_g\) and weight \(b_e\mathbf1\{y\ne P(e)\}\) on edge \(e\) with
answer \(y\). With its returned multiplier \(u\), set
\(b_e\gets\min\{1,ub_e\}\) on every edge. Any failed search or scale ends selection immediately
with output \(\varnothing\). To normalize \(p\), multiply all its weights
by a common factor and cap at \(1/s\) so that they sum to one.
\begin{algorithm}[H]
\caption{\textsc{Select}\((F,P,R,h)\)}\label{alg:Select}
\small
\begin{algorithmic}[1]
\Require \(g\) edges \(F\), guesses \(P\), shrink factor \(R\ge2\) with \(s=g/R\ge2n\), and round parameter \(h\).
\Ensure A set of at most \(\lfloor s\rfloor\) edges to revisit. Any failed search or scale returns \(\varnothing\).
\State Start with \(p_e=1/g\) and \(b_e=1\) on every edge. Use the mistakes to rescale \(b\).
\For{rounds \(i=1,\ldots,J(h)\)}
  \State Obtain \(C_i\) by \hyperref[rule:repeat-search]{repeated search} with weights \(sp_e\), proposals \(b_e\), and mass threshold \(K_g\).
  \State Halve \(p_e\) outside \(C_i\), then normalize \(p\) with cap \(1/s\).
  \State Halve \(b_e\) inside \(C_i\), then use the mistakes to rescale \(b\).
\EndFor
\State Let \(M\) contain the edges in at least half of the sets \(C_i\).
\State \Return \(M\) if \(|M|\le\lfloor s\rfloor\), and \(\varnothing\) otherwise.
\end{algorithmic}
\end{algorithm}

\begin{lemma}\label{lem:select}
Let \(F\) contain \(g\) edges on \(n\) vertices and let \(B\) be
the mistakes in their predicted directions \(P\). Suppose \(w=|B|\le U\)
for a public bound \(U\). Fix an integer \(R\ge2\) with \(g/R\ge2n\)
and \(w\le\gamma g/R\), where \(\gamma\) is the tolerance in
Lemma~\ref{lem:wsearch}. For the logarithmic retry budget \(s_0\)
and failure allowance \(\delta=2^{-s_0}\), put
\[
 K_g=nR+g(s_0+1)/n,\qquad
 J_0=\ln R+\ln(2+\min\{U,g\}/K_g).
\]
\textnormal{\textsc{Select}} always returns a set \(M\subseteq F\) of at most
\(\lfloor g/R\rfloor\) edges. It uses \(O(nJ_0)\) expected comparisons
and satisfies \(\Prb\{|B\setminus M|>2K_g\}=O(J_0\delta)\).
\end{lemma}
\begin{proof}
Let \(J=J(h)\) be the number of rounds. The choice of \(h\) gives \(J=O(J_0)\). There are two
distributions in each round. The public distribution \(p\) on all
edges gives weights \(a_e=sp_e\) of total \(s\), each at most one.
Thus \(a(B)\le w\le\gamma s\) as required by Lemma~\ref{lem:wsearch}.
If \(B\) is empty, the initial scale fails and the call ends.
Otherwise, on the mistakes the proposal weights give the distribution
\(D(e)=b_e/Z\), where \(Z=\sum_{e\in B}b_e>0\).
A complete batch draws independently from this law with replacement.
Rescaling the \(b_e\)'s and dividing by their new true sum \(Z'\)
gives precisely the update in Lemma~\ref{lem:halving} with cap \(1/Z'\).
Initially both distributions are uniform on their respective sets
whenever the initial scale succeeds.
If \(w<2K_g\), even returning the empty set meets the error bound.
Otherwise consider successful scales \(K_g\le Z'\le2K_g\) and accurate
sets \(C_j\) from Lemma~\ref{lem:wsearch}.

For \(p\) on all edges, round \(j\) halves the weights outside \(C_j\),
a set of mass \(1-a(C_j)/s\ge7/8\). Each edge of \(M\) is selected
in at least half the rounds, so its weight is halved at most \(J/2\)
times. If \(|M|\ge s\), its uniform law fits the cap \(1/s\), and
Lemma~\ref{lem:halving} gives
\(J\kappa\le\ln(g/|M|)\le\ln(g/s)=\ln R\).

For \(D\) on the mistakes, we halve weights inside \(C_j\), of mass
at least \(5/6\). Each mistake outside \(M\) is selected in fewer
than half the rounds. If \(|B\setminus M|\ge2K_g\), the uniform law
on this set fits every cap \(1/Z'\), since \(Z'\le2K_g\). The same
lemma gives
\(J\kappa\le\ln(w/|B\setminus M|)\le\ln(w/(2K_g))\).
Both conclusions contradict \(J\kappa>h\ln2\), since
\(R,w/(2K_g)\le2^h\). Hence \(|M|<s\) and \(|B\setminus M|<2K_g\).

Each attempt needs \(O(n^2/s+s_0)\) examples. The proposal budget
of \textsc{Batch} and the cost of \textsc{Scale} are both bounded by
\(O((n^2R+gs_0)/K_g)=O(n)\) by the definition of \(K_g\).
Lemma~\ref{lem:wsearch} adds \(O(n)\) expected direct comparisons.
The retry calculation after that lemma bounds the expected number of
attempts per round by \(3/2\), so the total expected cost is \(O(nJ)\).

For accuracy assume \(w\ge2K_g\). The initial scale and each new scale
put the true mistake weight in \([K_g,2K_g]\) except with probability
\(2\eta\) each. At a valid scale, a round's search fails to produce an
accurate set with probability at most \(3\eta+3^{-s_0}\) by the same
retry calculation. Conditional on past success these bounds apply at
every step. Their sum is at most \(2\eta+J(5\eta+3^{-s_0})=O(J_0\delta)\).
\end{proof}

\subsection{Refitting directions on the residual graph}\label{sec:refit-proof}
Now keep the edge set \(F\) fixed and change its guesses. Here \(g=|F|\) and \(2k\) is the allowed number of mistakes after
refitting. The weighted search tolerates a fixed mistake fraction
\(\gamma\). Its retry limit is \(s_0=\Theta(L)\), and we write
\(\delta=2^{-s_0}\) for the failure allowance.
Label the direction from smaller to larger identifier \(1\), and its
reverse \(0\). For each edge \(e\), let \(t(e,0)\) and \(t(e,1)\) be its label
weights. Use the least integer \(h\ge0\) with \(g\le2k\,2^h\), or a
larger round parameter supplied by the caller. The bound in this
subsection uses the least such \(h\).

At the start of a round, \(z(e)\) is the heavier label of \(e\), with
ties going to \(1\). Let \(a_e\) be the lighter weight and
\(A=\sum_{e\in F}a_e\). If \(A<\alpha k\), always taking the heavier
label loses at most \(A\) in true weight. Here \(\alpha\) is the weight
fraction allowed in a weighted search. Otherwise fit a vertex order with
\(\textsc{Fit}(a/A,\gamma)\), drawing independently with replacement,
and let \(P\) be its predicted directions. Look for places where the
heavier label would correct the fit. Run the \hyperref[rule:repeat-search]{repeated search}
with guesses \(P\), weights \(a\), and target test \(y=z(e)\). Its
mass threshold is a fixed small fraction of \(\alpha k\). Use proposal probability \(b_e=t(e,z(e))\) when \(P(e)\ne z(e)\)
and \(b_e=0\) when they agree. A complete batch
then consists of mistakes of \(P\). Let \(C\) be the set returned
by the search, using \(C=\varnothing\) on failure.

After each round, rescale the label weights with \(\textsc{Scale}(F,k,t)\).
Its sample uses the weight of the observed true label. Apply the returned
multiplier \(u\) to both labels of every edge, clipping each updated
weight at one. A multiplier exists because all weights are positive
and the branch that rescales has \(g>2k\).
\begin{algorithm}[H]
\caption{\textsc{Refit}\((F,P_0,k,h)\)}\label{alg:Refit}
\small
\begin{algorithmic}[1]
\Require \(g\) edges \(F\), initial guesses \(P_0\), mistake target \(2k\), and round parameter \(h\).
\Ensure One predicted direction for each edge of \(F\).
\State \textbf{if} \(g\le2k\) \textbf{then} \Return \(P_0\).
\State Give both labels of every edge weight \(t(e,0)=t(e,1)=3k/(2g)\).
\For{rounds \(i=1,\ldots,J(h)\)}
  \State \textbf{if} the total lighter weight \(A<\alpha k\) \textbf{then} use the heavier labels \(Q_i=z\).
  \State \textbf{otherwise} fit \(P\), find \(C\) (empty on failure), and use \(Q_i=z\) on \(C\) and \(Q_i=P\) elsewhere.
  \State Halve \(t(e,Q_i(e))\) at every edge, then rescale both labels.
\EndFor
\State \Return the majority label among the \(Q_i\) at each edge, with ties going to \(1\).
\end{algorithmic}
\end{algorithm}

\noindent\begin{minipage}{\linewidth}
\begin{lemma}\label{lem:refit}
Fix \(g\) edges on \(n\) vertices, their initial guesses, and a target
\(k\) at least a sufficiently large absolute multiple of \(n\).
Suppose \(g=O(k^2/n)\).
\textnormal{\textsc{Refit}} returns new guesses for all \(g\) edges using
\(O(n\ln(2+g/k))\) expected comparisons, with the constant depending
only on the one in the size assumption. For each fixed hidden order,
at most \(2k\) guesses are wrong except with probability
\(O(\ln(2+g/k)\delta)\), where \(\delta=2^{-s_0}\).
\end{lemma}
\end{minipage}\par
\begin{proof}
The lighter-weight cutoff is \(\alpha k=k/8\). Use one quarter of this,
\(k/32\), as the search mass threshold. It suffices that \(k\ge64n\).
Write \(g\le ck^2/n\) for the size assumption. If \(g\le2k\), returning the initial guesses suffices. Otherwise fix
the hidden order, write \(y_e\) for edge \(e\)'s true label and let
\(Z=\sum_e t(e,y_e)\) be the total weight on true labels. Initially
\(Z=3k/2\). We first show that whenever \(k\le Z\le2k\), one round
correctly predicts at least two thirds of this weight with high probability.

\smallskip\noindent\emph{One round.}
At each edge let \(z(e)\) be the heavier label, \(a_e\) the lighter
weight, and \(A=\sum_e a_e\le Z\). If \(A<k/8\), predicting \(z\)
everywhere costs less than \(Z/8\) in wrong weight. Otherwise
\(A\ge k/8\ge8n\). Fit an order to independent draws from \(a/A\)
with replacement. By Lemma~\ref{lem:fit-sample}, its prediction \(P\)
has wrong \(a\)-weight at most \(\gamma A\), except with probability
\(\eta=e^{-s_0}\).

The fit controls the lighter weights. It can still be wrong on an edge
whose true label carries the heavier weight, namely when \(P(e)\ne z(e)=y_e\). Let
\(M\) be the sum of the heavier weights \(t(e,z(e))\) on these edges.
A completed batch samples them independently with replacement,
in proportion to those weights. If \(M\ge k/32\) and the fit is
accurate, the retry bound after Lemma~\ref{lem:wsearch} gives a set
\(C\) missing at most \(M/6\) of this weight, except with probability
\(3\eta+3^{-s_0}\). If \(M<k/32\), even an empty return misses less
than \(k/32\). In every case \(a(C)\le A/8\).

Inside \(C\) we predict the heavier label \(z(e)\). Whenever it is
wrong, the true label has weight \(a_e\), so all mistakes inside \(C\)
cost at most \(a(C)\le A/8\) in true weight.

Outside \(C\) we use the fitted prediction \(P\). Where \(P(e)=z(e)\),
a mistake again has true weight \(a_e\), and the fit bounds their sum
by \(\gamma A\). Where the two labels disagree, \(P\) is wrong exactly
when \(z(e)=y_e\). These are the heavier mistakes missed by the search,
of total weight at most \(\max\{M/6,k/32\}\). Adding the contributions
gives at most \((1/8+1/32+1/6)Z<Z/3\), since \(A,M,k\le Z\) and
\(\gamma\le1/32\).

\smallskip\noindent\emph{Majority over rounds.}
Halving the predicted label halves true weight exactly on correctly
predicted edges. All weights are positive, so for \(g>2k\) the empirical
sum in \textsc{Scale} eventually reaches \(g>3k/2\) and a root exists.
Except with probability \(2\eta\), the new true sum \(Z'\) lies in
\([k,2k]\). Dividing by \(Z'\) gives the capped update of
Lemma~\ref{lem:halving}, with hit mass at least \(2/3\) and cap \(1/Z'\).
The initial true-label distribution is uniform. If the final majority
were wrong on a set of at least \(2k\) edges, its uniform law would
fit every cap and its average number of hits would be at most \(J(h)/2\).
Lemma~\ref{lem:halving} would give \(J(h)\kappa\le\ln(g/(2k))\),
contrary to \(g/(2k)\le2^h\) and \(J(h)\kappa>h\ln2\).

\smallskip\noindent\emph{Cost and failure probability.}
There are \(J(h)=O(\ln(2+g/k))\) rounds. A fit costs \(O(n+s_0)=O(n)\).
When a search is used, \(A\ge k/8\), so an attempt needs
\(O(n^2/A+s_0)\) examples. Its proposal budget and the scale cost
are bounded by
\[
 O\!\left(\frac{n^2g}{k^2}+\frac{g s_0}{k}\right)=O_c(n).
\]
Indeed \(g\le ck^2/n\) bounds the first term by \(cn\), and the
second by \(s_0\sqrt{cg/n}=O_c(n)\) since \(g\le n^2\) and
\(s_0=O(\sqrt n)\). Given an accurate fit there are at most \(3/2\)
attempts in expectation, even for small \(M\). An inaccurate fit costs
at most \(g\) further comparisons by caching and contributes at most
\(g\eta\le1\) in expectation. These cost bounds hold for every starting
history. Conditional on past success, the fit, search and scale fail
with total probability at most \(6\eta+3^{-s_0}\) per round. Summing
over the rounds gives the stated bounds.
\end{proof}

\section{The starting passes and the terminal sweep}\label{sec:passes}
Each stage receives an edge set \(F\) of size \(f\le n2^b\).
All stages use the original vertex count \(n\) and \(L=\lfloor\log_2 n\rfloor+1\). The initial
exponent is a power of two at most \(2L\), and each dense stage halves
it. Thus each stage exponent \(b\) is a power of two and \(b\le2L\).

Use a terminal sweep when \(b^2\le C_{\rm sw}L\). The sweep can then
spend \(O(nb^2)\) comparisons within the \(O(nL)\) budget.
Otherwise the stage is \emph{dense}. It starts by fitting guesses to a
mistake allowance \(nS\). To set \(S\), halve the exponent \(b\) a fixed
number of times and raise two to the resulting power. Thus \(\log_2 S\)
is a fixed small fraction of \(b\). We use this same \(S\) for every cut
in the stage.

\begin{proof}[Choice of the stage parameters]
Use six halvings, so \(S=2^{b/64}\), and take \(C_{\rm sw}=2^{32}\).
We verify \(\max\{2b,\ln(4+n),L\}\le b^2\le S^{1/16}\).
Since \(L\ge1\), a dense power of two \(b\)
is at least \(2^{17}\).
Also \(n<2^L\) gives \(\ln(4+n)\le 8L<b^2\). For the right inequality,
\(b^2\le2^{b/1024}=S^{1/16}\) holds at \(b=2^{17}\).
Doubling \(b\) multiplies the left side by four and squares the right
side, so the inequality holds at every later power of two.
\end{proof}

A starting pass selects a smaller edge set several times without changing
any guesses, then refits that last set. The next pass starts on all the
stage edges with the revised guesses. Random draws are fresh and the
comparison cache is shared.

\subsection{Reducing the starting mistake allowance}
One pass uses an integer exponent \(a\le b\) and shrink factor \(R=2^a\).
For all sufficiently large \(a\) with \(R\ge L\), a pass starting
with at most \(nR^3\) mistakes takes \(O(nb)\) expected comparisons
and leaves at most \(nR^2\) mistakes except with probability \(O(b\delta)\).
Here \(s_0\) is the logarithmic retry limit,
\(\delta=2^{-s_0}\) the failure allowance, and \(\gamma\) the fraction of
wrong weight allowed in a weighted search.

\smallskip\noindent\emph{One pass.}
Start with all edges \(M=F\) and their current guesses \(P\). Write
\(g=|M|\). While \(g\ge nR^4/\gamma\), run
\(\textsc{Select}(M,P|_M,R,3a)\), where \(P|_M\) denotes the guesses
on \(M\). Pad its return with other edges of \(M\) in public identifier
order until it has exactly \(\lfloor g/R\rfloor\) edges. Use this
padded set as the next \(M\) and update \(g\).
When the loop ends, replace the guesses on \(M\) by
\(\textsc{Refit}(M,P|_M,k,h)\). Take \(k=\Theta(nR^2)\), a fixed
small share of the pass's output mistake allowance. Use \(h=2a+O(1)\),
with a fixed offset large enough that \(2^h\ge g/(2k)\) when selection stops.
Keep the original guesses on \(F\setminus M\).

\begin{proof}[One-pass bound]
Take \(k=nR^2/8\) and \(a\ge64\). Throughout selection the guesses stay fixed, so \(U=nR^3\) bounds the
mistakes on every retained subset. The loop runs only when
\(U\le\gamma g/R\) and \(g/R\ge2n\), as Lemma~\ref{lem:select}
requires. Its missed-mistake allowance is \(2K_g\), where
\(K_g=nR+g(s_0+1)/n\). Since \(K_g\ge nR\), we have \(U/K_g\le R^2\).
Thus \(h=3a\) satisfies both \(R\le2^h\) and \(U\le2K_g2^h\).
Each selection costs \(O(na)\) in expectation and exceeds its allowance
with probability \(O(a\delta)\). Padding can only reduce the number
of mistakes left outside the selected set.

\smallskip\noindent\emph{Refitting.}
The stopping rule gives \(g<(64/\gamma)k^2/n\) and
\(a\ge64\) gives \(k\ge64n\). Also \(g/(2k)<4R^2/\gamma\).
The search tolerance satisfies \(1/\gamma=4s^4+s^2+s\le8s^4\)
with \(s=1024\), so \(2^{64}\ge4/\gamma\). Hence \(h=2a+64\)
satisfies \(2^h\ge g/(2k)\). Lemma~\ref{lem:refit} gives the same
\(O(na)\) cost and \(O(a\delta)\) failure probability for the refit.

\smallskip\noindent\emph{Adding the costs and mistakes.}
If there are \(p\ge1\) selections, the last one starts with at most
\(f/R^{p-1}\) edges and requires at least \(nR^4/\gamma\ge nR\).
Hence \(R^p\le f/n\le2^b\), or \(pa\le b\). This also holds for \(p=0\).
Since \(a\le b\), the \(p\) selections and one refit together cost
\(O(nb)\) in expectation, and their total failure probability is
\(O(b\delta)\). On success, the mistakes left outside the refit sum to at most
\[
        2pnR+\frac{4f(s_0+1)}{n}.
\]
Indeed each selection loses at most \(2K_g\) mistakes and the successive
sizes \(g\) sum to at most \(2f\). For the first term,
\(pa\le b\le2L\le2R\) and \(a\ge64\) give
\(2pnR\le 4nR^2/a\le nR^2/16\). For the second, \(f\le n^2\) and
\(s_0=32L\le32R\) give \(4f(s_0+1)/n\le4n(32R+1)\le nR^2/4\)
since \(R=2^a\) and \(a\ge64\). The refit adds at most \(2k=nR^2/4\) mistakes.
The total is below \(nR^2\), proving the one-pass improvement.
\end{proof}

\phantomsection\label{alg:Start}To run \(\textsc{Start}(F,b)\), initialize
every edge of \(F\) with its larger identifier first and set \(t=b/8\).
While \(8t>\log_2 S\), run a pair of passes, the first with exponent
\(a=3t\) and the second with \(a=2t\). Each pass starts on all of \(F\)
with the current guesses. Halve \(t\) after the pair. When
\(8t=\log_2 S\), return the current prediction on \(F\).

\begin{lemma}\label{lem:coarse}
Fix a dense stage of exponent \(b\), with \(f=|F|\le n2^b\) edges.
Let \(nS\) be the stage's starting mistake allowance.
For each hidden order, \(\textnormal{\textsc{Start}}(F,b)\) uses \(O(nb)\) expected
comparisons. If \(B\) is the mistake set in its returned prediction,
then \(f\,\Prb\{|B|>nS\}=O(nb)\).
\end{lemma}

\begin{proof}
The one-pass estimate above turns an input bound \(n2^{3a}\) into
an output bound \(n2^{2a}\). Two passes halve an exponent \(8t\) as follows.
\[
  n2^{8t}\ \xrightarrow{\ a=3t\ }\ n2^{6t}
            \ \xrightarrow{\ a=2t\ }\ n2^{4t}.
\]
Indeed the first pass allows exponent \(9t\ge8t\), and its output
exponent \(6t\) is exactly the second pass's input allowance.
Initially all \(f\le n2^b\) guesses may be wrong. Take \(t=b/8\)
for the first pair and halve \(t\) after each pair. Six successful
pairs leave at most \(n2^{b/64}=nS\) mistakes.

Every pass parameter lies between \(b/128\) and \(3b/8\).
These parameters are integers at least \(64\), since a dense \(b\) is
a power of two at least \(2^{17}\). They satisfy the other one-pass
condition \(2^a\ge2^{b/1024}=S^{1/16}\ge L\).
Conditional on all previous passes succeeding, each pass therefore
costs \(O(nb)\) in expectation and fails with probability \(O(b\delta)\).
Summing over twelve passes bounds the cost through the first failure
by \(O(nb)\) and the probability of any failure by \(O(b\delta)\).
After a failure at most \(f\) more comparisons can enter the cache.
Only a failure can leave more than \(nS\) mistakes, so the extra
expected work and \(f\Prb\{|B|>nS\}\) are both \(O(fb\delta)=O(b)\),
using \(f\delta\le n^2\delta\le1\).
\end{proof}

\subsection{Finishing once the graph is small enough}\label{sec:terminal}
In a terminal call, \(|F|\le n2^b\) and \(b^2=O(L)\), where
\(L=\lfloor\log_2 n\rfloor+1\). Each step halves the remaining edge count, so the sweep reaches
its stopping threshold of \(4n\) edges within \(b\) steps.

\phantomsection\label{alg:Sweep}The terminal procedure \(\textsc{Sweep}(F,b)\)
starts with \(M=F\) and a prediction \(P\) placing the larger identifier first on each edge.
While \(|M|>4n\), fit an order by
\(\textsc{Fit}(\operatorname{Unif}(M),\gamma/2)\) using independent
uniform draws with replacement. Update \(P\) on \(M\) to follow that
order. Call \(\textsc{Select}(M,P|_M,2,b)\) and pad the returned set with
edges of \(M\) in public order until it has exactly \(\lfloor|M|/2\rfloor\)
edges. Use that set as the next \(M\). At \(|M|\le4n\), return the
current predictions \(P\) on all of \(F\).

Write \(f=|F|\) for the initial number of edges and \(g=|M|\) for the
number in one iteration. Each uniform fit draw selects a given current
edge with probability \(1/g\).

For the cost bound, each fit uses \(O(n+L)=O(n)\) sample positions.
Lemma~\ref{lem:fit-sample} bounds its mistake fraction by \(\gamma/2\)
except with probability \(\eta=e^{-s_0}\le\delta=2^{-s_0}\), where \(s_0\)
is the logarithmic retry budget. Hence an
accurate fit gives \(w\le\gamma g/2\), and the loop guard gives \(g/2>2n\),
as Lemma~\ref{lem:select} requires.

The original size \(f\le n2^b\) bounds the number of errors on every
residual set. At size \(g\) the selection allowance is \(2K_g\), with
\(K_g=2n+g(s_0+1)/n\). Since \(K_g\ge n\), we have \(f/(2K_g)\le2^b\) and \(R=2\le2^b\),
so \(h=b\) supplies enough rounds. Conditional on the preceding history, fitting costs \(O(n)\).
An accurate fit gives \(O(nb)\) expected work for selection. An
inaccurate fit has probability at most \(\delta\), and the cache bounds
its additional comparisons by \(f\). There are at most \(b\) calls, so
the expected cost is \(O(nb^2+bf\delta)=O(nL)\), using \(f\delta\le1\).
Across the calls the probability that a fit or selection exceeds its
error allowance is \(O(b^2\delta)\). On success the frozen errors sum
to at most \(4bn+4f(s_0+1)/n\), since the sizes of the successive sets
sum to at most \(2f\). The final \(4n\) or fewer edges contribute at most
\(4n\) mistakes. Including at most \(f\) mistakes on a failed run gives
\(O(nL+fb^2\delta)=O(nL)\) expected mistakes, also for an empty input.

\section{Freezing guesses at different scales}\label{sec:route}
Fix a dense stage with \(|F|\le n2^b\). Write \(nS\) for the mistake
allowance used to fit its starting prediction.
\phantomsection\label{alg:Route}The procedure \(\textsc{Route}(F,P,b)\)
keeps the prediction \(P\) from \(\textsc{Start}(F,b)\) fixed and
passes at most \(n2^{b/2}\) edges to the next stage. This target is a
factor \(2^{b/2}\) below the initial size bound. At that shrink factor,
the quadratic term in Lemma~\ref{lem:cut} gives too large a bound on
missed mistakes. We therefore arrange the cuts in layers. Higher layers
use larger shrink factors and send discarded edges down for another
cut. Only the bottom layer freezes guesses, using a constant shrink factor.

\subsection{When a layer is processed}
Index the layers from the bottom, starting at zero. Layer \(i\) is due
once every \(p_i=2^{i+1}\) ticks. Its shrink factor \(r_i\) limits the
fraction moving up to \(1/r_i\). The bottom factor is fixed, and we
square it at each higher layer, so \(r_{i+1}=r_i^2\). Thus
\(\log_2 r_i=\Theta(p_i)\). The top layer \(h\) has period
\(\Theta(\log_2 S)\), and the schedule runs for \(T=\Theta(b)\) ticks.

\begin{proof}[Choice of layer scales]
Take \(r_i=2^{8p_i}\), choose \(h\) with \(r_h^{16}=S\), and set \(T=2b\).
Then \(p_h=(\log_2 S)/128=b/8192\). Every dense \(b\) is a power of two
at least \(2^{17}\), so this is one of the periods \(2,4,8,\ldots\).
\end{proof}

All edges start at the top, with the other layers empty.
Number the ticks \(\tau=0,\ldots,T-1\). At tick \(\tau\), process layer \(i\)
when \(\tau+1\equiv2^i\pmod{2^{i+1}}\). The condition says that \(2^i\)
is the exact power of two dividing \(\tau+1\), so at most one layer is due.
If it would be above \(h\), this tick performs no operation.
For instance the successive layers due at ticks \(0\) through \(7\) are
\(0,1,0,2,0,1,0,3\). An empty layer costs nothing.

Remove the entire batch \(M\) from the due layer at the start of its tick.
Its density is \(|M|/n\), using the original vertex count. If it falls
below the cut's density threshold \eqref{eq:density-floor} for \(r_i\)
and \(S\), defer \(M\) to the next stage.
Otherwise \(\textsc{Cut}\) takes the batch, its fixed guesses, the shrink
factor \(r_i\), and the allowance \(nS\). It starts each attempt with
\(n\) independent uniform draws from the batch with replacement. The cut
selects a set \(C\) of at most \(|M|/r_i\) edges to move up. The remaining
edges move down. At the top an upward edge stays in place. At the bottom
a downward edge leaves the layers and its guess is frozen.

For example, suppose a cut at layer \(1\) sends an edge \(e\) down.
Layer \(1\) is due at ticks \(\tau\equiv1\pmod4\), so layer \(0\)
processes \(e\) on the next tick, which is even. If the batch at
layer \(0\) falls below its density cutoff, the whole batch goes to
the next stage. Otherwise the cut at layer \(0\) either selects \(e\)
and sends it back to layer \(1\), or omits \(e\) and freezes its
current guess \(P(e)\).

After the last tick, let \(F'\) consist of the deferred edges and all
edges still in layers. Return \((P|_{F\setminus F'},F')\), the frozen
guesses and the edges to revisit.

\begin{lemma}\label{lem:size}
If a dense stage starts with at most \(n2^b\) edges, routing leaves at
most \(n2^{b/2}\) unresolved on every run. These are precisely the
deferred edges and the edges still waiting in layers.
\end{lemma}
\begin{proof}
First count edges still waiting. In a layer of period \(p\), let \(c\)
be the number of ticks until that layer is due, with \(c=0\) when it
is due now. Give each waiting edge weight \(2^{4p+c}\). Frozen and
deferred edges have weight zero. We show that the total weight falls
by at least half at each tick.

An idle layer has \(c>0\), so its edges lose half their weight when
the countdown falls by one. In a due layer each of the \(|M|\) edges
in its batch has weight \(g=2^{4p}\). Since the countdown in a layer
of period \(p'\) is less than \(p'\), the next weight there is at most
\(2^{5p'}\). A downward edge therefore weighs at most \(2^{5p/2}\le g/4\)
(\(p\ge2\)), or zero at the bottom. An upward edge weighs at most
\(2^{10p}\), also a valid bound when it stays at the top. At most
\(|M|2^{-8p}\) edges go up, so together they weigh at most
\(|M|2^{2p}\le |M|g/4\). The two directions together retain at most
half the batch weight. A deferred batch retains none.

At the top period \(p_h=b/8192\), the initial weight is at most
\(n2^b\,2^{5p_h}\).
After \(2b\) halvings at most \(n\) active edges
remain, since \(5p_h\le b\) and each active edge weighs at least one.

Now count deferrals. Every layer has \(r\le r_h=S^{1/16}\), and
\(\ln(4+n)\le S^{1/16}\). Since \(1+S\le2S\), the density cutoff
is at most \((2S^{9/8})^4\le S^{16}\).
At most one batch per tick is deferred, each with at most \(nS^{16}\)
edges. Using \(T=2b\le S\), the total residual size is
\[
       |F'|\le n+TnS^{16}\le n+nS^{17}\le nS^{32}=n2^{b/2}.\qedhere
\]
\end{proof}

\begin{lemma}\label{lem:frozen}
Fix a hidden order and a dense stage of exponent \(b\). If the starting
prediction meets its mistake allowance \(nS\), routing uses \(O(nb)\)
expected comparisons and freezes \(O(nb)\) wrong guesses in expectation.
\end{lemma}
\begin{proof}
Condition on the history before a tick. At most one batch is processed.
Its number \(W\) of mistakes is at most \(nS\), since the prediction stays
fixed. A deferred batch costs no comparisons, and Lemma~\ref{lem:cut}
bounds the expected cost of any cut by \(O(n)\). This gives the comparison
bound after \(T\) ticks.

To bound frozen mistakes, charge each mistake according to its layer.
Recall that \(r_{i+1}=r_i^2\), and extend this rule one level beyond
the top \(h\). Put \(D_i=C r_i^8\) for a sufficiently large absolute
\(C\ge1\). A mistake in layer \(i\) has charge \(1/D_{i+1}\), a frozen
mistake has charge \(1/D_0\), and a deferred mistake has charge zero.
Initially every mistake is at the top, where \(D_{h+1}=CS\). The
initial total charge is therefore at most \(n\).

Consider a cut at layer \(i\). Write \(r=r_i\) and \(D=D_{i+1}=Cr^{16}\),
so the old batch charge is \(W/D\). Each mistake sent down now costs
\(1/(Cr^8)\). By Lemma~\ref{lem:cut}, their total expected charge
satisfies, for its absolute constant \(C_*\),
\begin{equation}\label{eq:price}
 \frac{C_*nr^2}{Cr^8}\ln^2(2+r+W/n)
       \le \tfrac14(n+W/D).
\end{equation}
Indeed \(2+r+W/n\le D(1+W/(nD))\). For \(x\ge1\) we have
\(\ln x\le8x^{1/8}\), hence \(\ln^2 x\le64x^{1/4}\).
Substitution bounds the left side by
\(64C_*C^{-3/4}r^{-2}(n+W/D)\), using
\((1+W/(nD))^{1/4}\le1+W/(nD)\).
Choosing \(C\) with \(64C_*C^{-3/4}\le1/4\) proves \eqref{eq:price} in every layer.

Below the top, moving up at least halves a mistake's old charge.
The expected \emph{increase} from the whole batch is thus at most
\((n+W/D)/4+W/(2D)-W/D\le n\).
At the top the upward charge can stay the same. Since \(W/D\le n\) there, the increase is again at most \(n\). Deferral can only reduce charge.
After \(T\) ticks the expected total charge is at most \(n(T+1)\).
Each frozen mistake contributes \(1/D_0\), so their expected number is at
most \(D_0n(T+1)\). The bottom weight \(1/D_0\) is fixed and \(T=2b\),
which gives \(O(nb)\) for both bounds.
\end{proof}

\section{The sorting algorithm and proof of Theorem~\ref*{thm:main}}\label{sec:overview}
Algorithm~\ref{alg:Sort} calls the predictor on the original edge set.
Each recursive call receives a subset \(F\) and a public exponent \(b\)
with \(|F|\le n2^b\), where \(n\) is always the original vertex count.
If \(b^2\le C_{\rm sw}L\), the sweep assigns all remaining directions
and the recursion ends. Otherwise the starting passes fit guesses on
\(F\), routing freezes some of them, and the predictor recurses on the
remaining edges with exponent \(b/2\). Here
\(L=\lfloor\log_2 n\rfloor+1\) and \(C_{\rm sw}\) is the fixed sweep cutoff.

\begin{algorithm}[H]
\caption{\textsc{Predict}\((F,b)\)}\label{alg:Predict}
\small
\begin{algorithmic}[1]
\Require An edge set \(F\) on the original \(n\) vertices and a power of two \(b\) with \(|F|\le n2^b\).
\Ensure One guessed direction for each edge in \(F\).
\State Set \(L=\lfloor\log_2 n\rfloor+1\).
\State \textbf{if} \(b^2\le C_{\rm sw}L\) \textbf{then} \Return \(\algcall{Sweep}{F,b}\).
\State \(P\gets\algcall{Start}{F,b}\). \Comment{Fit directions on the current edges.}
\State \((Q,F')\gets\algcall{Route}{F,P,b}\). \Comment{Freeze \(Q\) and set aside the unresolved edges \(F'\).}
\State \(P'\gets\algcall{Predict}{F',b/2}\).
\State \Return \(Q\cup P'\).
\end{algorithmic}
\end{algorithm}

On the seven-vertex graph with ten edges in Figure~\ref{fig:example},
\(L=\lfloor\log_2 7\rfloor+1=3\) and \(b_0=4\). Its ten edges
fit below \(4n=28\), so the initial guesses go straight to repair. On the
complete graph with ten vertices, \(L=4\), \(b_0=8\), and the \(45\) edges exceed the cutoff \(4n=40\).
Each fit draw chooses one of the 45 edges uniformly with
replacement. Selection and padding leave \(\floor{45/2}=22\) edges, so
the sweep returns its current guesses.

\begin{proof}[Proof of Theorem~\ref{thm:main}]
Fix the hidden order and condition on the history at the start of a
dense stage with \(f\le n2^b\) edges. The starting passes use \(O(nb)\)
expected comparisons by Lemma~\ref{lem:coarse}. If the resulting
prediction meets the stage's mistake allowance \(nS\),
Lemma~\ref{lem:frozen} bounds both the expected routing comparisons
and the expected frozen mistakes by \(O(nb)\). If the prediction
exceeds this allowance, routing can make at most \(f\) new comparisons
and freeze at most \(f\) wrong edges. Lemma~\ref{lem:coarse} bounds
\(f\) times the probability of this event by \(O(nb)\). Thus the same
\(O(nb)\) bounds hold after averaging over the starting prediction.

Initially \(n<2^L\le2^{b_0}\), so \(|E|\le n^2\le n2^{b_0}\).
On every run Lemma~\ref{lem:size} preserves the edge bound with
exponent \(b/2\). Each new stage uses fresh randomness and can reuse its
cached answers. The sets of edges frozen in distinct stages are disjoint.
Thus the dense stages together
contribute \(O(n)(b_0+b_0/2+\cdots)=O(nL)\) to each expectation,
since \(b_0\le2L\). The one terminal sweep contributes
\(O(nb^2+nL)=O(nL)\), since \(b^2\le C_{\rm sw}L\) there.
Using \(L=\Theta(\ln(2+n))\), we obtain
\begin{equation}\label{eq:prediction-total}
 \E[\text{predictor comparisons}]=O(n\ln(2+n)),\qquad
 \E[\text{prediction mistakes}]=O(n\ln(2+n)).
\end{equation}

These bounds hold for the same predictor on every hidden order. Now fix
a promised order. Given a prediction with \(w\) mistakes, repair always
recovers the order and uses \(O(n\ln(2+n)+w)\) expected additional
comparisons with fresh randomness (Section~\ref{sec:repair}). Averaging
over the prediction and using \eqref{eq:prediction-total} bounds the total
expected cost by \(Cn\ln(2+n)\) for an absolute \(C\). This is \(O(n\log n)\)
for \(n\ge2\), and one vertex needs no comparisons.
\end{proof}

\section*{AI assistance}
\addcontentsline{toc}{section}{AI assistance}
We worked interactively with GPT-6 Astra in our agent harness to prove the \(O(n\log n)\) expected comparison bound. We guided the model by suggesting proof strategies and giving feedback on its arguments. We also used OpenAI Codex to help write the manuscript.


\begin{thebibliography}{99}

\bibitem[Alqasem et~al.(2024)Alqasem, Aravinda, Marsiglietti, and Melbourne]{aamm}
Alqasem, A., Aravinda, H., Marsiglietti, A., and Melbourne, J. (2024).
\href{https://doi.org/10.1137/22M1539514}{On a conjecture of Feige
for discrete log-concave distributions}.
\emph{SIAM Journal on Discrete Mathematics}, 38(1), 93--102.

\bibitem[Banerjee and Richards(2016)]{br}
Banerjee, I., and Richards, D. (2016).
\href{https://doi.org/10.4230/LIPIcs.SWAT.2016.22}{Sorting under forbidden comparisons}.
\emph{15th Scandinavian Symposium and Workshops on Algorithm Theory (SWAT)}, LIPIcs 53, 22:1--22:13.

\bibitem[Behnezhad and Ferrante(2026)]{bf}
Behnezhad, S., and Ferrante, S. (2026).
\href{https://arxiv.org/abs/2611.06745}{Generalized sorting via four-cycles}.
arXiv:2611.06745.

\bibitem[Cormen et~al.(2009)Cormen, Leiserson, Rivest, and Stein]{clrs}
Cormen, T.~H., Leiserson, C.~E., Rivest, R.~L., and Stein, C. (2009).
\href{https://mitpress.mit.edu/9780262033848/introduction-to-algorithms/}{\emph{Introduction to Algorithms}},
3rd edition. MIT Press.

\bibitem[Cortes et~al.(2019)Cortes, Greenberg, and Mohri]{cgm}
Cortes, C., Greenberg, S., and Mohri, M. (2019).
\href{https://doi.org/10.1007/s10472-018-9613-y}{Relative deviation
learning bounds and generalization with unbounded loss functions}.
\emph{Annals of Mathematics and Artificial Intelligence}, 85, 45--70.

\bibitem[Cover and Thomas(1991)]{ct}
Cover, T.~M., and Thomas, J.~A. (1991).
\href{https://doi.org/10.1002/0471200611}{\emph{Elements of Information Theory}}.
John Wiley \& Sons.

\bibitem[Cuckler and Kahn(2009)]{ck}
Cuckler, B., and Kahn, J. (2009).
\href{https://doi.org/10.1007/s00493-009-2360-2}{Hamiltonian cycles in Dirac graphs}.
\emph{Combinatorica}, 29(3), 299--326.

\bibitem[Dubhashi and Panconesi(2009)]{dp}
Dubhashi, D.~P., and Panconesi, A. (2009).
\href{https://doi.org/10.1017/CBO9780511581274}{\emph{Concentration of Measure
for the Analysis of Randomized Algorithms}}. Cambridge University Press.

\bibitem[Floyd and Warmuth(1995)]{fw}
Floyd, S., and Warmuth, M. (1995).
\href{https://doi.org/10.1007/BF00993593}{Sample compression, learnability,
and the Vapnik-Chervonenkis dimension}. \emph{Machine Learning}, 21, 269--304.

\bibitem[Halikias et~al.(2021)Halikias, Klartag, and Slomka]{hks}
Halikias, D., Klartag, B., and Slomka, B.~A. (2021).
\href{https://doi.org/10.5802/afst.1674}{Discrete variants of
Brunn--Minkowski type inequalities}.
\emph{Annales de la Facult\'e des sciences de Toulouse. Math\'ematiques},
30(2), 267--279.

\bibitem[Hoeffding(1963)]{hoeffding}
Hoeffding, W. (1963).
\href{https://doi.org/10.1080/01621459.1963.10500830}{Probability
inequalities for sums of bounded random variables}.
\emph{Journal of the American Statistical Association}, 58, 13--30.

\bibitem[Huang et~al.(2011)Huang, Kannan, and Khanna]{hkk}
Huang, Z., Kannan, S., and Khanna, S. (2011).
\href{https://doi.org/10.1109/FOCS.2011.54}{Algorithms for the generalized sorting problem}.
\emph{IEEE Symposium on Foundations of Computer Science (FOCS)}, 738--747.

\bibitem[Khanna et~al.(2026)]{kps}
Khanna, S., Putterman, A., and Song, J. (2026).
\href{https://arxiv.org/abs/2611.08397}{A near-optimal generalized sorting algorithm}.
arXiv:2611.08397.

\bibitem[Kuszmaul and Narayanan(2022)]{kn}
Kuszmaul, W., and Narayanan, S. (2022).
\href{https://doi.org/10.1109/FOCS52979.2021.00105}{Stochastic and worst-case generalized sorting revisited}.
\emph{IEEE Symposium on Foundations of Computer Science (FOCS~2021)}, 1056--1067. \href{https://arxiv.org/abs/2111.07222}{Extended version}.

\bibitem[Lu et~al.(2021)]{lu}
Lu, P., Ren, X., Sun, E., and Zhang, Y. (2021).
\href{https://doi.org/10.1137/1.9781611976496.13}{Generalized sorting with predictions}.
\emph{Symposium on Simplicity in Algorithms (SOSA)}, 111--117.

\bibitem[Mumey(2026)]{mumey}
Mumey, B. (2026).
\href{https://arxiv.org/abs/2612.06121}{Polynomial-time generalized sorting via compressed error isolation}.
arXiv:2612.06121.

\bibitem[Sauer(1972)]{sauer}
Sauer, N. (1972).
\href{https://doi.org/10.1016/0097-3165(72)90019-2}{On the density of families of sets}.
\emph{Journal of Combinatorial Theory, Series A}, 13(1), 145--147.

\bibitem[Shalev-Shwartz and Ben-David(2014)]{ssbd}
Shalev-Shwartz, S., and Ben-David, S. (2014).
\href{https://doi.org/10.1017/CBO9781107298019}{\emph{Understanding Machine
Learning: From Theory to Algorithms}}. Cambridge University Press.

\bibitem[Shelah(1972)]{shelah}
Shelah, S. (1972).
\href{https://doi.org/10.2140/pjm.1972.41.247}{A combinatorial problem;
stability and order for models and theories in infinitary languages}.
\emph{Pacific Journal of Mathematics}, 41(1), 247--261.

\bibitem[Warmuth and Kuzmin(2008)]{wk}
Warmuth, M.~K., and Kuzmin, D. (2008).
\href{https://www.jmlr.org/papers/v9/warmuth08a.html}{Randomized online PCA
algorithms with regret bounds that are logarithmic in the dimension}.
\emph{Journal of Machine Learning Research}, 9, 2287--2320.
\end{thebibliography}
\end{document}